%% file: iclr2027_conference_revision.tex
\documentclass{article} %
\usepackage{iclr2027_conference,times}

\input{math_commands.tex}

\usepackage{hyperref}
\hypersetup{pdftitle={Query-Free Adversarial Face Generation via Reference-Conditioned Composition}, pdfauthor={Chanwoo Hwang, Seunghun Paik, Changjin Kim, Jae Hong Seo}}
\usepackage{url}

\title{Query-Free Adversarial Face Generation \\ via Reference-Conditioned Composition}

\author{Chanwoo Hwang, Seunghun Paik, Changjin Kim \& Jae Hong Seo\thanks{Corresponding author.} \\
Department of Mathematics \& Research Institute for Natural Sciences, Hanyang University \\
\texttt{\{aa5568,whitesoonguh,changjinkim,jaehongseo\}@hanyang.ac.kr}
}

\input{preamble}

\iclrfinalcopy %
\begin{document}

\maketitle
\lhead{} %

\begin{abstract}

Face recognition is widely deployed for identity verification in security-sensitive applications.
Verification accepts faces whose representations lie sufficiently close to a reference, defining an acceptance region in a space learned to discriminate identities.
Attribute information remains encoded alongside identity even though this objective neither specifies it nor explicitly constrains its variation within the accepted region.
Motivated by this coexistence, we study query-free adversarial face generation using a public gallery and accessible recognition models as surrogates for an unseen target model.
The goal is to find a representation that yields a face with a chosen race or gender different from the reference, while the target model accepts it as the reference identity.
A global approximation of the chosen attribute class produces a candidate representation by projecting the reference representation onto it, but fitting the approximation without the reference obscures the class representations nearest to that reference.
We instead form a new representation through reference-conditioned composition, ranking the chosen-class gallery by similarity to the reference and composing the nearest representations.
Across independently trained models, gallery representations ranked near the reference tend to remain near it, as do their compositions; aggregating surrogate rankings further improves transfer.
Our attack reaches success rates up to 94.3\% on AWS Rekognition and 95.0\% on Tencent Cloud at default thresholds; at the stricter settings recommended by AWS for law-enforcement use and documented by Tencent at a false match rate of $10^{-5}$, it retains rates up to 55.0\% and 80.0\%, respectively.

\end{abstract}

\input{text_revision/1_Introduction}

\input{text_revision/2_Problem_Setup}

\input{text_revision/3_Revised}

\input{text_revision/4_Proposed}

\input{text_revision/5_Evaluation}

\input{text_revision/6_Discussion}
\input{text_revision/7_RelatedWork}

\input{text_revision/8_Conclusion}

\newpage
\subsection*{AI Use Statement}

In this work, we used generative AI tools, including Anthropic Claude Opus 5 and OpenAI ChatGPT 5.6 Sol, to assist with literature retrieval and to edit and polish author-provided manuscript text.
We also used these tools to assist with the implementation of author-designed experiments, including drafting and debugging data-processing, evaluation, and visualization code.
The authors checked the retrieved literature against primary sources, reviewed and tested AI-assisted code, and verified the reported results against the corresponding experimental artifacts.
The authors made the final decisions regarding the experimental design, interpretation, claims, and manuscript content, and take responsibility for the final content of this work.

\subsection*{Ethics statement}

\paragraph{Research Purpose and Societal Relevance.}
This work studies a security failure mode in face recognition: a generated face may receive a chosen race or gender label while being accepted as a reference identity.
Our purpose is to characterize how identity and attribute information jointly encoded in learned representations can produce this failure, and to support the evaluation and mitigation of such risks.
The experiments are not used for operational identification, access decisions, or decisions about any depicted individual.
Characterizing this attack surface under a query-free threat model can inform representation auditing, verification policies, and future defenses.

\paragraph{Interpretation of Demographic Attributes.}
Race and gender labels are used as operational categories for constructing and evaluating the attack, not as biological definitions or universal demographic ground truth.
They derive from dataset annotations and automated classifiers rather than self-identification, and their definitions, coverage, and errors may differ across groups.
Differences in attack outcomes across the reported classes may therefore reflect the data and attribute evaluators and should not be interpreted as evidence that any demographic group is inherently more vulnerable.
Our conclusions are limited to the stated labeling and evaluation protocols and make no claims about the identities or attributes of depicted individuals.

\paragraph{Data, Models, and Commercial Services.}
This study did not recruit participants, interact with individuals, or collect new human-subject data.
We used existing face datasets for academic research, and controlled-access datasets were obtained through the providers' prescribed institutional channels.
Third-party models were obtained from public research releases or authorized contributors and were used subject to the applicable terms.
Commercial API experiments were limited to pairwise face comparisons, did not create persistent enrollments or identity databases, and were conducted using the available provider privacy settings.

\paragraph{Potential Misuse and Responsible Disclosure.}
Although this work is intended to support security analysis and defense, the method could be misused to facilitate impersonation or deceptive demographic presentation.
No deployed system was attacked: the commercial evaluation consists of pairwise comparisons of benchmark images, which create no enrollment and involve no person outside those datasets.
We disclosed the findings to the evaluated providers, and the released code excludes commercial query clients and withholds the datasets, the gallery, and the model weights that a run would require.

\subsection*{Reproducibility Statement}
Section~\ref{sec:setup} defines the threat model and joint success criterion, Section~\ref{sec:transfer} specifies the proposed constructions, and Section~\ref{sec:evaluation} describes the datasets, model roles, evaluation metrics, and operating points.
The appendix provides the preprocessing and gallery-construction procedures, threshold calibration, hyperparameters, commercial evaluation protocols, and complete class-wise results and ablations.
Our repository at \url{https://github.com/Cryptology-Algorithm-Lab/query-free-advface-generation} provides the construction and the open-source evaluation code, the fixed configurations, the calibrated thresholds, the environment specification, and instructions for obtaining each dataset and model.
It stops where a representation would be handed to an inverse model, which is third-party work that the repository neither carries nor drives.
Third-party datasets and model weights, the attribute-partitioned gallery, and the intermediate representation and generated-image collections are not redistributed, because of their access conditions, licenses, and storage requirements.
Code for querying commercial services is not released.

\subsubsection*{Acknowledgments}
We thank the anonymous reviewers for their helpful comments and feedback.
This work was supported in part by the National Research Foundation of Korea (NRF) grant funded by the Korea government (MSIT) (No. RS-2026-25617428), and in part by the Culture, Sports and Tourism Research and Development Program through the Korea Creative Content Agency grant funded by the Ministry of Culture, Sports and Tourism (No. RS-2024-00332210).

\bibliography{iclr2027_conference}
\bibliographystyle{iclr2027_conference}

\clearpage
\appendix
\input{sections_revision/appendix}

\end{document}

%% file: math_commands.tex
\usepackage{amsmath,amsfonts,bm}

\def\eqref#1{equation~\ref{#1}}

\def\1{\bm{1}}

\DeclareMathAlphabet{\mathsfit}{\encodingdefault}{\sfdefault}{m}{sl}
\SetMathAlphabet{\mathsfit}{bold}{\encodingdefault}{\sfdefault}{bx}{n}

%% file: preamble.tex
\usepackage{graphicx}
\usepackage{subcaption}
\usepackage{float}
\IfFileExists{placeins.sty}{\usepackage{placeins}}{\newcommand{\FloatBarrier}{}}

\usepackage{xcolor}

\usepackage{booktabs}
\usepackage{array}
\newlength{\qcell}
\newcommand{\qlab}[1]{\raisebox{\dimexpr0.5\qcell-0.5\height\relax}[0pt][0pt]{#1}}
\newcommand{\tcell}[2]{\shortstack{#1\\[1pt]#2}}
\usepackage{colortbl}          %
\usepackage{multirow}
\usepackage{wrapfig}

\usepackage{kotex}
\usepackage{amsthm}
\newtheorem{conjecture}{Conjecture}

%% file: text_revision/1_Introduction.tex
\input{text_revision/revision_commands}
\section{Introduction}
\label{sec:intro}
Face recognition (FR) has been widely used for identity verification, and it has recently been deployed in various security-sensitive applications, e.g., access control, border management systems, or eKYC. 
This has motivated extensive research on understanding security threats against these systems, and various attacks and countermeasures have been actively studied~\citep{sharif2016accessorize, dong2019efficient, zhang2021mipgan, nguyen2022master, paik2024towards, paik2026certifiable, kim2025idface}.
Notably, recent studies have shown that such threats can be realized in practice, targeting commercial FR APIs that serve as a backbone in several real-world applications~\citep{an2023imu, li2023sibling, kim2026breaking, paik2026casting}.

Meanwhile, a growing body of work investigates the intrinsic structure of the representations learned by FR models.
Although these representations are trained to encode identity-related information by default, they are known to contain by-products as well.
\revtext{In particular, prior studies have identified structure associated with demographic attributes, e.g., race or gender, in the representation space~\citep{hill2019deep, leroy2025attributes}.}

\revtext{Such attribute information can be exploited to craft \textit{adversarial faces}: generated faces with demographic attributes different from a reference that are nevertheless accepted as that reference identity~\citep{kim2025non}.}
\revtext{In real-time selfie-based profile verification, a platform compares a live selfie with a profile photograph to grant verified status.
An attacker could upload a demographically altered profile photograph that remains biometrically matched to their unmodified live selfie.
Verified status could then lend credibility to the altered demographic presentation.}

\revtext{We study how to construct a face with a chosen attribute that an unseen verifier accepts against a supplied reference, without accessing that verifier during construction (Section~\ref{sec:setup}).
We first isolate construction choices by studying reference similarity and decoded attribute preservation under an available recognition model and its paired inverse model, without using the target verifier (Sections~\ref{sec:att_geo} and~\ref{sec:transfer:local}).
We then analyze and improve this construction's transfer across independently trained models (Section~\ref{sec:transfer:shared}), before evaluating joint success under unseen target verifiers (Section~\ref{sec:evaluation}).}
\revtext{Our contributions follow this progression:}
\begin{itemize}
    \item \revtext{\textbf{Diagnosing global attribute approximations (Sections~\ref{sec:attribute-subsphere}--\ref{sec:operation:space}).}
    We evaluate global PCA approximations in terms of geometric fit to the chosen class and attribute preservation after decoding, revealing a trade-off within the evaluated family.}

    \item \revtext{\textbf{Reference-conditioned construction (Sections~\ref{sec:referenc-gallery-under-projection} and~\ref{sec:transfer:local}).}
    We show that global projection changes reference--gallery rankings, motivating selection of nearby class images by their original similarities.
    We uniformly average the selected representations.
    Controlled comparisons separate selection from coefficient fitting and show that closer reference reconstruction can reduce decoded attribute preservation.}

    \item \revtext{\textbf{Construction-specific transfer analysis and improvement (Section~\ref{sec:transfer:shared}).}
    We diagnose transfer of image selection through cross-model ordering agreement and examine the reference similarity of selected images and their compositions.
    Stronger agreement is associated with higher generated-image attack success.
    Aggregating surrogate rankings improves joint success under both unseen open-source targets, with averaging and decoding fixed.}

    \item \revtext{\textbf{Evaluation under unseen verifiers (Section~\ref{sec:evaluation}).}
    We evaluate open-source recognition--inverse configurations and commercial services, including AWS CompareFaces~\citep{rekognition} and Tencent Cloud~\citep{tencent}.
    Across the five classes, acceptance as the reference identity reaches 78.0\%--94.3\% on AWS and 63.7\%--95.0\% on Tencent at default thresholds.
    Under stricter settings, including AWS's recommendation for law-enforcement use~\citep{aws2026publicsafety}, the rates are 29.3\%--55.0\% and 42.7\%--80.0\%, respectively.}
\end{itemize}

%% file: text_revision/revision_commands.tex
\newif\ifrevisioncolors
\revisioncolorsfalse
\ifdefined\RevisionCleanCopy
  \revisioncolorsfalse
\fi
\DeclareRobustCommand{\revtext}[1]{%
  \ifrevisioncolors
    {\color{black}#1}%
  \else
    #1%
  \fi
}
\pdfstringdefDisableCommands{\def\revtext#1{#1}}

%% file: text_revision/2_Problem_Setup.tex
\section{Background and Problem Formulation}
\label{sec:setup}

\paragraph{Face Recognition and Verification.}

For a set $\mathcal X$ of face images, an FR model $E:\mathcal X\rightarrow\mathbb S^{d-1}$ maps each image to its representation, a unit vector.
Such models are trained with metric-learning objectives under which the cosine similarity of two representations is large for the same identity and small for different identities.
A model accepts a pair of images as the same identity when the cosine similarity of their representations exceeds a preset decision threshold $\tau$.

\paragraph{Threat Model and Attack Objective.}
\newcommand{\attackoverviewfile}{figures/threat_model.png}
\newcommand{\attackoverviewwidth}{0.4\linewidth}
\begin{wrapfigure}{R}{\attackoverviewwidth}
    \vspace{-\intextsep}
    \centering
    \IfFileExists{figures/threat_model.png}{%
        \includegraphics[width=\linewidth]{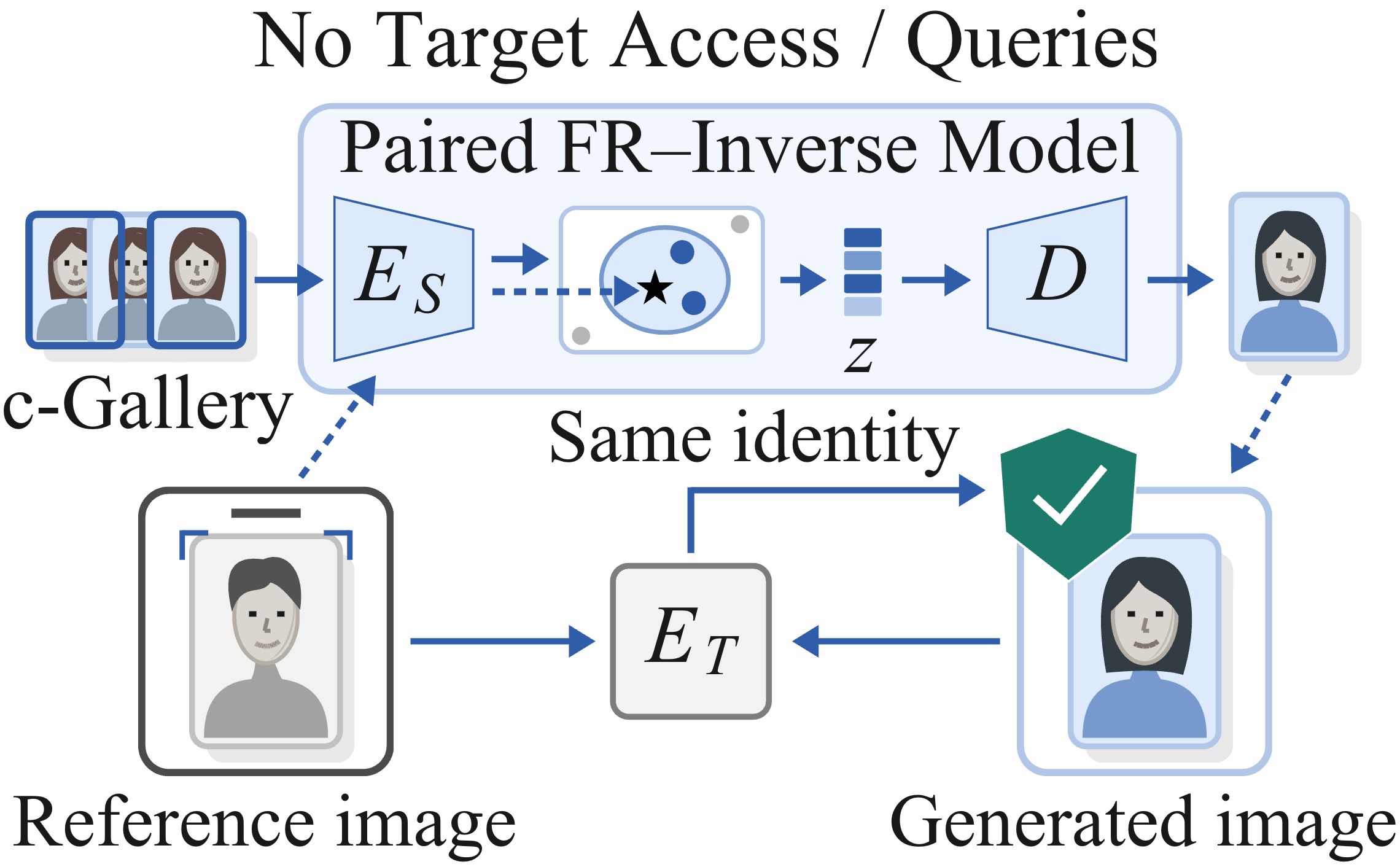}%
    }{%
        \fbox{\parbox[c][0.678\linewidth][c]{\dimexpr\linewidth-2\fboxsep-2\fboxrule\relax}{\centering Attack overview}}%
    }
    \caption{\revtext{Query-free adversarial face generation and target verification.}}
    \label{fig:attack-overview}
    \vspace{-1.5\baselineskip}
\end{wrapfigure}
The attacker holds a public face gallery $\mathcal I\subset\mathcal X$.
\revtext{The gallery is organized into class galleries $\mathcal I_c\subset\mathcal I$ for attribute labels $c\in\mathcal C$.}
The attacker also holds publicly available recognition models $E$ and, paired with one of them, a fixed pretrained inverse model $D:\mathbb S^{d-1}\rightarrow\mathcal X$, trained to generate a face image of the identity that a unit representation encodes.
The existence of such an inverse model has been reported in various types of biometrics~\citep{mai2018reconstruction, wijewardena2022fingerprint, hwang2026scores}. 
The deployed verifier uses a target model $E_T$, which the attacker neither holds nor can query.

\noindent\revtext{Starting from a reference image $x$, the attacker chooses a class $c\in\mathcal C$ to which the reference does not belong.}
Using only the gallery and the models it holds, the attacker constructs a unit representation $z$ and generates $\widehat x=D(z)$ without optimization in image space or in the generator latent space. 

\revtext{We evaluate the generated image $\widehat x$ with a fixed attribute classifier $a:\mathcal X\rightarrow\mathcal C$.
Joint success is defined by $a(\widehat x)=c$ and $\left\langle E_T(\widehat x),E_T(x)\right\rangle\ge\tau$.}
\revtext{Figure~\ref{fig:attack-overview} illustrates this setting.}

%% file: text_revision/3_Revised.tex
\section{Global Approximation of Attribute Representations}
\label{sec:att_geo}

\revtext{We ask how global approximation affects reference similarity and decoded attribute preservation under an available recognition model and its paired inverse model.
We exclude the target verifier to isolate these effects from cross-model transfer.}

\revtext{We examine two consequences of fitting a reference-independent candidate space: how faithfully it represents the chosen class, and how projection changes reference--gallery similarities.
Our analysis of PCA-based subspheres reveals a trade-off between representation fit and decoded attribute preservation, while projection can change the ranks of initially nearby class images.
These findings motivate the reference-conditioned construction in Section~\ref{sec:transfer:local}.}

\subsection{Revisiting Subsphere Approximations of Attribute Manifolds}
\label{sec:attribute-subsphere}
\revtext{We call the region of representation space sampled by $E(\mathcal I_c)$ the \emph{attribute manifold} for class $c$.
Prior work identifies attribute-dependent structure in face representations on $\mathbb S^{d-1}$~\citep{leroy2025attributes}.
The attribute subsphere conjecture of \citet{kim2025non} posits that this region contains a $k$-subsphere with high probability.
Their method, NAFG, constructs a reference-independent candidate $\mathbb S_c^k$ from the span of the class gallery's top-$k$ principal components, using $k=100$.}

\paragraph{\revtext{Projection-Based Construction.}}
\revtext{For a reference image $x$ outside class $c$, let $z_{c,k}^{\mathrm{proj}}$ denote the metric projection of $E(x)$ onto $\mathbb S_c^k$.
Decoding yields the candidate $x':=D(z_{c,k}^{\mathrm{proj}})$.
We next assess how faithfully this space represents the class and preserves reference--gallery similarities.}

\subsection{How Faithfully Does the Subsphere Represent the Attribute Class?}
\label{sec:operation:space}
\revtext{We ask whether the fitted subsphere provides a useful candidate space for generating images of the chosen class.
We assess its geometric fit in the recognition space where it is constructed, and attribute preservation through the inverse model paired with that space.
Holding the recognition model $E$, its inverse model $D$, and attribute classifier $a$ fixed, we vary $k$ and measure coverage and validity:}
\begin{itemize}
    \item \textit{Coverage}: \revtext{For an orthonormal basis matrix $B_{c,k}$ of the underlying subspace, coverage is the mean projection norm $C_{c,k}:=\mathbb{E}_{x}[\|B_{c,k}^{\top} E(x) \|_{2}]$ over class-$c$ evaluation images.}

    \item \textit{Validity}: \revtext{For $z$ uniform on $\mathbb S_c^k$, validity is $V_{c,k}:=\mathrm{Pr}[a(D(z))=c]$, the probability that the decoded image is assigned to class $c$.}
\end{itemize}

\revtext{Since $\|B_{c,k}^{\top}E(x)\|_2=\max_{z\in\mathbb S_c^k}\langle E(x),z\rangle$, $C_{c,k}$ measures the mean cosine similarity to the nearest point on the subsphere.
Validity depends on the sampling rule, inverse model, and attribute classifier.
The ideal values $C_{c,k}=1$ and $V_{c,k}=1$ correspond, respectively, to class representations lying on the subsphere and uniform samples decoding to images assigned to class $c$, almost surely.}

For analysis, we assume $\revtext{\mathbb{E}_{x}}[E(x)] = \vec{0}$; Appendix~\ref{app:meanterm} shows that this is immaterial.

\begin{figure*}[t]
    \centering
    \begin{subfigure}[t]{0.32\textwidth}
        \centering
        \includegraphics[width=\linewidth]{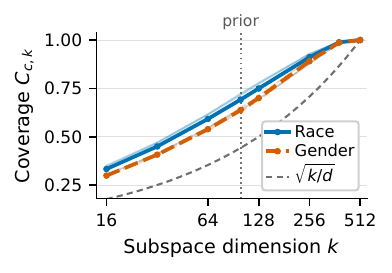}
        \caption{Coverage}
        \label{fig:coverage}
    \end{subfigure}\hfill
    \begin{subfigure}[t]{0.32\textwidth}
        \centering
        \includegraphics[width=\linewidth]{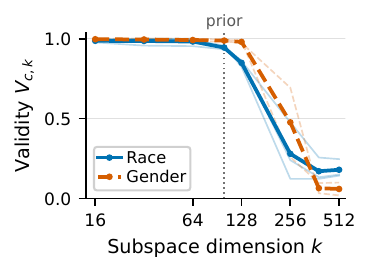}
        \caption{Validity}
        \label{fig:validity}
    \end{subfigure}\hfill
    \begin{subfigure}[t]{0.32\textwidth}
        \centering
        \includegraphics[width=\linewidth]{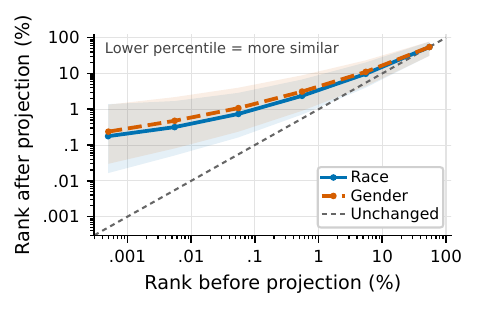}
        \caption{Reference--gallery ranks}
        \label{fig:similarity-ordering}
    \end{subfigure}
    \caption{Coverage $C_{c,k}$ (a) and validity $V_{c,k}$ (b) evaluated from the PCA $k$-subsphere over attribute classes: White, Black, and Asian for races, and Male and Female for gender.
    The vertical line marks the $k=100$ setting used by NAFG. Figure (c) shows the post-projection positions of groups defined by pre-projection rank percentile; lines are attribute-family means, and shading summarizes classwise interquartile ranges.
    Throughout, $E$ is ArcFace~\citep{deng2019arcface}, $D$ is Arc2Face~\citep{papantoniou2024arc2face}, and $a$ is FairFace~\citep{karkkainen2021fairface}.
    }
    \label{fig:space-audit}
    \vspace{-10pt}
\end{figure*}

\paragraph{Coverage of the Attribute Subsphere.}
\revtext{We estimate $C_{c,k}$ using images from FairFace~\citep{karkkainen2021fairface}, whose attribute labeling coincides with our selected $a$.
By isotropy and Jensen's inequality, a unit vector distributed uniformly on $\mathbb S^{d-1}$ has mean projection norm at most $\sqrt{k/d}$ onto any fixed $k$-dimensional subspace.
Figure~\ref{fig:coverage} shows $\sqrt{k/d}<C_{c,k}<1$ for the evaluated $k<d$.
Class representations thus concentrate toward, but extend beyond, the fitted span.}

\paragraph{\revtext{Validity of the Attribute Subsphere.}}
\revtext{Coverage alone does not establish whether points on the fitted subsphere decode to images assigned to class $c$.
We evaluate the fitted PCA candidates across dimensions using $V_{c,k}$ to assess attribute preservation after decoding.}

\revtext{We uniformly sample $N$ points from $\mathbb S_c^k$ by drawing $\gamma_i\sim\mathcal N(0,I_k)$ and setting $z_i=B_{c,k}\gamma_i/\|\gamma_i\|_2$.
The Monte Carlo estimate of $V_{c,k}$ is the fraction of decoded images $\hat{x}_i:=D(z_i)$ with $a(\hat{x}_i)=c$.
Figure~\ref{fig:validity} reports $V_{c,k}$ for the five evaluated attribute classes as $k$ ranges from $16$ to $512$.
With FairFace as $a$, validity drops sharply for every class as $k$ increases from $128$ to $256$.}

\paragraph{Coverage-Validity Trade-Off.}
\revtext{Figures~\ref{fig:coverage} and~\ref{fig:validity} show a coverage--validity trade-off: coverage increases with $k$, while validity drops sharply at larger dimensions.
Within the evaluated PCA family, greater coverage need not improve decoded attribute preservation.
Appendix~\ref{app:generality} reports consistent trends under alternative model choices and evaluates validity under projection-induced sampling.}

\revtext{Coverage and uniform validity characterize the fitted subsphere at the class level.
For the joint objective, similarities between the reference and individual class images are also relevant to identity acceptance.
We next examine how global projection affects these similarities.}

\subsection{Reference--Gallery Similarities under Global Projection}
\label{sec:referenc-gallery-under-projection}
\revtext{We ask whether information outside the fitted span contributes to the reference-specific local structure.
The class subsphere is fitted without the reference, which enters the construction only through projection.
We decompose the original reference--gallery similarities into retained and excluded components, then compare the rankings before and after projection.
The measurements show that projection changes the positions of initially nearest class images.}

For a reference image $x$ and a gallery image $g\in\mathcal I_c$, let $u=E(x)$, $v=E(g)$, $P_{c,k}=B_{c,k}B_{c,k}^{\top}$, and $P_{c,k}^{\perp}=I-P_{c,k}$.
For $P_{c,k}u\neq 0$, the projection-based construction gives
$z_{c,k}^{\mathrm{proj}}=P_{c,k}u/\lVert P_{c,k}u\rVert_2$.
Orthogonality gives
\begin{equation}
\langle u,v\rangle
=
\underbrace{\langle P_{c,k}u,P_{c,k}v\rangle}_{\text{retained}}
+
\underbrace{\langle P_{c,k}^{\perp}u,P_{c,k}^{\perp}v\rangle}_{\text{excluded}}.
\label{eq:span-score-decomposition}
\end{equation}
The retained term satisfies
$\langle P_{c,k}u,P_{c,k}v\rangle
=\lVert P_{c,k}u\rVert_2
\langle z_{c,k}^{\mathrm{proj}},v\rangle$.
\revtext{For a fixed reference, $\lVert P_{c,k}u\rVert_2$ is a positive constant across gallery images, so the retained term induces the same ranking as the projected reference.}
The excluded term contributes to the original reference--gallery score but not to the projected score, so its variation across gallery images can change their relative ranks.

\revtext{For each reference, we rank the same class images by cosine similarity to $u$ and to $z_{c,k}^{\mathrm{proj}}$, keeping gallery representations fixed.
We express descending ranks, starting at one, as percentages of the evaluated gallery size.
Lower percentiles indicate greater similarity; ties follow the sorting procedure.
At the prior attack's $k=100$ setting, we group images by their pre-projection rank percentiles and report each group's median post-projection percentile.}

\revtext{Figure~\ref{fig:similarity-ordering} shows that the initially nearest class images have substantially larger median rank percentiles after projection.
Together with Equation~(\ref{eq:span-score-decomposition}), this indicates that information outside the fitted span contributes to the reference-specific local structure.
These observations motivate selecting class images by their original similarities to the reference, without first fitting a global approximation.
Section~\ref{sec:transfer:local} examines how selection and composition affect both requirements after generation.}

%% file: text_revision/4_Proposed.tex
\section{Local Construction and Cross-Model Transfer}
\label{sec:transfer}

\revtext{Section~\ref{sec:referenc-gallery-under-projection} shows that global projection changes reference--gallery rankings.
We therefore select class images using their original similarities to the reference under the source model $E_S$ paired with $D$ (Figure~\ref{fig:local-construction-overview}).
Section~\ref{sec:transfer:local} evaluates this selection and compares uniform averaging with reconstruction-fitted coefficients using the available recognition--inverse pair.
Section~\ref{sec:transfer:shared} then analyzes and improves the construction's cross-model transfer.}

\subsection{Reference-Conditioned Selection and Uniform Averaging}
\label{sec:transfer:local}

\leavevmode\revtext{We examine how reference-conditioned selection and combination coefficients affect the joint objective.
Selection determines the image set; coefficients determine the combined representation.
The comparisons below show that selection improves generated-image similarity to the reference, whereas fitting coefficients to better match the reference representation can reduce attribute preservation after generation.}
For a gallery image $g\in\mathcal I_c$, define $s_E(g,x):=\langle E(g),E(x)\rangle$.
\revtext{We select the $\ell$-nearest class images under $E_S$ and normalize the uniform mean of their original representations:}
\WFclear
\begin{equation}
\begin{aligned}
\mathcal N_\ell^{S}(x,c)
&:=\operatorname{kNN}_{\ell}\!\left(x;\mathcal I_c,s_{E_{S}}\right),
&&\text{selected images},\\
z_\ell^{S}(x,c)
&:=\frac{\sum_{g\in\mathcal N_\ell^{S}(x,c)}E_S(g)}
{\left\lVert\sum_{g\in\mathcal N_\ell^{S}(x,c)}E_S(g)\right\rVert_2},
&&\text{\revtext{normalized mean}}.
\end{aligned}
\label{eq:local-construction}
\end{equation}

\newcommand{\localoverviewfile}{figures/schematic.pdf}
\newcommand{\localoverviewwidth}{0.48\linewidth}
\begin{wrapfigure}{R}{\localoverviewwidth}
    \vspace{-\intextsep}
    \centering
    \IfFileExists{figures/schematic.pdf}{%
        \includegraphics[width=\linewidth]{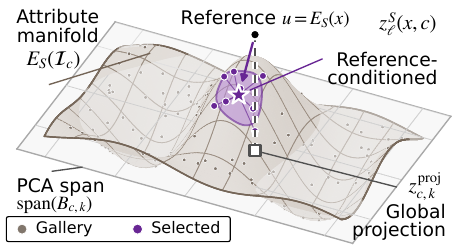}%
    }{%
        \fbox{\parbox[c][0.633\linewidth][c]{\dimexpr\linewidth-2\fboxsep-2\fboxrule\relax}{\centering Global projection\\[0.5em]and local composition}}%
    }
    \captionsetup{skip=4pt}
    \caption{\revtext{Schematic comparison of global projection and reference-conditioned composition.
    The dashed segment illustrates displacement under global projection.}}
    \label{fig:local-construction-overview}
    \vspace{-1\baselineskip}
\end{wrapfigure}
\leavevmode\revtext{We decode $z_{\ell}^{S}(x,c)$ with $D$.
With $D$ fixed, we vary selection under uniform coefficients, then vary coefficients with the selected images fixed.
We evaluate generated-image similarity to the reference with the source model ArcFace and chosen-class assignment with FairFace.}

\paragraph{Reference-Conditioned Selection.} 

\begin{wrapfigure}{R}{0.49\linewidth}
    \vspace{-\baselineskip}
    \centering
    \includegraphics[width=\linewidth]{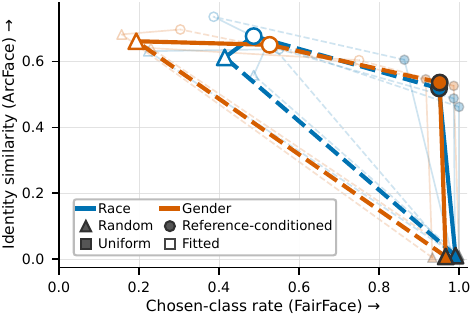}
    \captionsetup{skip=4pt}
    \caption{\revtext{Selection and coefficient ablation ($\ell{=}2^{10}$; $300$ references per class).
    Generated-image metrics: FairFace chosen-class assignment and ArcFace similarity to the reference.}}
    \label{fig:selection-weighting}
    \vspace{-2\baselineskip}
\end{wrapfigure}

\leavevmode\revtext{Images in the class gallery share the chosen attribute but differ in their similarity to the reference.
We compare $\mathcal N_\ell^S(x,c)$ with an equally sized random subset of the same class gallery, using uniform coefficients for both.
Figure~\ref{fig:selection-weighting} shows higher generated-image similarity to the reference under reference-conditioned selection in every evaluated class, while random selection yields similarity near zero.
Appendix~\ref{sec:appendix:span-selection} compares projected and original selection scores using both generated-image metrics.}

\paragraph{\revtext{Uniform Averaging vs. Fitted Coefficients.}}

Neighbor selection does not specify how to compose the representations.
\revtext{We compare uniform averaging with coefficients fitted to the reference representation.
For $g_1,\ldots,g_\ell\in\mathcal N_\ell^S(x,c)$, we obtain $\lambda_i\geq 0$ by nonnegative least-squares reconstruction of $E_S(x)$ and normalize them to sum to one.
The resulting representation is $z_\ell^{\mathrm{fit}}:=\frac{\sum_{i=1}^{\ell}\lambda_i E_S(g_i)}{\|\sum_{i=1}^{\ell}\lambda_i E_S(g_i)\|_2}$.
Since fitting targets representation-space reconstruction, we evaluate its effect on both reference similarity and chosen-class assignment after generation.}

\noindent\revtext{With the selected images fixed, fitting yields higher ArcFace similarity to the reference but substantially lower FairFace chosen-class assignment than uniform averaging in every evaluated class (Figure~\ref{fig:selection-weighting}).
Chosen-class assignment also decreases when coefficients are fitted to a random subset, so the reduction is not specific to nearest-neighbor selection.
Thus, fitting coefficients for reference reconstruction can compromise attribute preservation after generation, even when all selected images belong to the chosen class.}

\noindent\revtext{These comparisons support reference-conditioned selection and uniform averaging: selection improves generated-image similarity to the reference, while uniform averaging better preserves the chosen attribute than reconstruction fitting under the evaluated conditions.
We next examine how the selected neighbors and their compositions behave across recognition models.}

\begin{figure*}[t]
    \centering
    \begin{subfigure}[t]{0.315\textwidth}
        \centering
        \includegraphics[width=\linewidth]{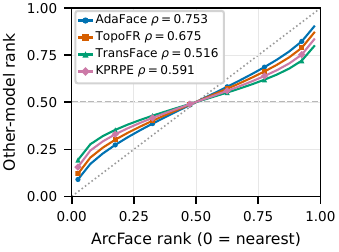}
        \caption{Broad relative ranks.}
    \end{subfigure}\hfill%
    \begin{subfigure}[t]{0.315\textwidth}
        \centering
        \includegraphics[width=\linewidth]{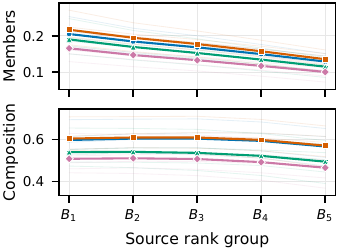}
        \caption{Selection and composition.}
    \end{subfigure}\hfill%
    \begin{subfigure}[t]{0.33\textwidth}
        \centering
        \includegraphics[width=\linewidth]{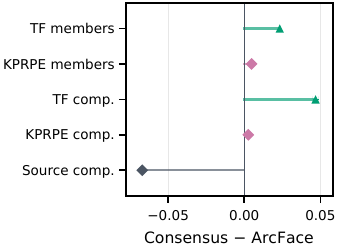}
        \caption{Effect of rank consensus.}
        \label{fig:consensus-transfer}
    \end{subfigure}
    \caption{Cross-model transfer and rank consensus.
    \revtext{(a) Mean gallery ranks along the ArcFace ordering, shown on a relative $0$--$1$ scale;}
    gray lines indicate identical ranks and shuffled pairs.
    (b) Member and composition similarities for lower-ranked groups; colors follow (a), faint curves show classes, bold curves their equal-class mean.
    (c) Changes from ArcFace-only selection to three-surrogate rank consensus at $\ell=2^{10}$;
    Source comp. is the pre-decoding ArcFace composition similarity.
    }
    \label{fig:locality-transfer}
    \vspace{-10pt}
\end{figure*}

\subsection{Cross-Model Transfer}
\label{sec:transfer:shared}
\revtext{We examine why images selected under $E_S$ can remain useful under an inaccessible $E_T$, and how to improve this transfer.
We first compare reference--gallery orderings across models, then examine whether the selected images and their normalized mean representations remain similar to the reference within each model.
For these comparisons, we use target models to measure transfer, while image selection and generation use only the available surrogates and the paired inverse model.
The resulting observations motivate multi-surrogate selection, whose effect we evaluate through cross-model similarities and generated-image attack success.}

\paragraph{\revtext{Shared Reference--Gallery Ordering.}}
\revtext{Prior work studies cross-model correspondence by fitting orthogonal or more general linear maps between face representations~\citep{mcneely2022canonical,rubab2026face}.
In score-based face reconstruction, \citet{kim2024scores} use almost-isometry to motivate similarity transfer and reconstruction through a local inverse model.
An exact isometry of unit-sphere representations would preserve reference--gallery similarities and give identical nearest-image sets under a common tie rule.
For our selection rule, identical orderings are the ideal case: they yield the same selected images even when similarity values differ.
We therefore diagnose transfer of our image-selection step through ordering agreement, starting with this conjecture.}

\revtext{For a reference $x$ and a common gallery $\mathcal G$ of $n\ge 2$ images, let $r_E(g\mid x,\mathcal G)\in\{1,\ldots,n\}$ denote the descending rank of $s_E(g,x)$, with ties resolved by the sorting procedure.
Let $\mathbf r_E(x;\mathcal G):=(r_E(g\mid x,\mathcal G))_{g\in\mathcal G}$ collect these ranks, and let $\widetilde{\mathbf r}_E:=\mathbf r_E-\frac{n+1}{2}\mathbf 1$ denote its mean-centered version.
Their Pearson correlation is the Spearman correlation of the tie-broken orderings used for selection; one indicates identical orderings.
Let $P_{\mathrm{ref}}$ denote the reference-image distribution.}

\begin{conjecture}[Cross-model transfer of relative ordering]
\label{conj:local-order-transfer}
\revtext{For independently trained source and target models, gallery orderings have positive mean Spearman correlation over reference images:}
\begin{equation}
\revtext{%
\rho_{S,T}(x;\mathcal G)
:=\frac{\langle\widetilde{\mathbf r}_{E_S},\widetilde{\mathbf r}_{E_T}\rangle}
{\lVert\widetilde{\mathbf r}_{E_S}\rVert_2\lVert\widetilde{\mathbf r}_{E_T}\rVert_2},
\qquad
\mathbb E_{x\sim P_{\mathrm{ref}}}[\rho_{S,T}(x;\mathcal G)]>0.}
\label{eq:local-order-transfer}
\end{equation}
\end{conjecture}
\revtext{The conjecture concerns gallery-wide agreement on average, allowing models to assign different scores and select different nearest images.
For our construction, we examine whether this relation persists within the chosen class and near the top of the source ordering.
We separately evaluate the reference similarity of their normalized mean, since it depends on the arrangement of the selected representations as well as their individual similarities.}

\revtext{We compare ArcFace with four models: AdaFace and TopoFR-R100, the other two available surrogates, and TransFace-L and ViT-KPRPE, which are excluded from selection (Section~\ref{sec:evaluation}).
We first test the conjecture on $300$ references, balanced across LFW, CFP-FP, and AgeDB, and a common gallery of $500{,}000$ images without attribute filtering.
Figure~\ref{fig:locality-transfer}(a) shows positive associations between ArcFace gallery ranks and those of all four comparison models, with mean Spearman correlations of $0.516$--$0.753$.
To obtain a chance-level baseline, we randomly reassign one model's ranks to gallery images while keeping the reference fixed.
This breaks the image correspondence between the two orderings, reducing mean correlations to within $0.001$ of zero.}

\paragraph{Chosen-Class Selection and Composition.}
\revtext{We next test whether selecting images nearer the reference under the source yields higher reference similarity under other models, both for individual images and for their composition.
Within each class gallery $\mathcal I_c$, we compare five equal-size groups $B_1^S,\ldots,B_5^S$ at progressively later positions in the upper source ordering.}
\revtext{For a comparison model $E_M$, we measure the mean reference similarity $\bar s_M(B)$ of individual group members and the reference similarity $s_M^{\mathrm{comp}}(B)$ of their normalized mean representation, encoding all images with $E_M$.
These quantities assess selection and composition, respectively.
Composition similarity also depends on alignment among the member representations, since $s_M^{\mathrm{comp}}(B)=|B|\bar s_M(B)/\lVert\sum_{g\in B}E_M(g)\rVert_2$.}
\revtext{Figure~\ref{fig:locality-transfer}(b) shows that mean member similarity decreases from $B_1^S$ to $B_5^S$ under all four comparison models.
Composition similarity remains nearly unchanged across the first three groups and decreases for the two later groups.
Thus, the source ordering remains informative after composition, although selecting a nearer group does not always increase composition similarity.}
\revtext{Appendix~\ref{app:nearest-set-overlap} shows that high source-ranked images enter the target's top ranks more often than random images, despite low overlap between the source and target nearest-image sets.
To evaluate transfer through the full generation process, Section~\ref{sec:evaluation} measures generated-image similarity $\langle E_T(D(z)),E_T(x)\rangle$ after composition under $E_S$ and decoding with $D$.}

\paragraph{Multi-Surrogate Selection.}
\revtext{Source-based selection remains informative across models, but their nearest-image sets differ.
We aggregate surrogate ranks to favor class images that multiple models place near the reference, reducing the influence of preferences specific to any one model.
We test whether this improves reference similarity under unseen targets and generated-image attack success.}
\revtext{Let $E_1,\ldots,E_K$ denote the available surrogate models, with $E_1=E_S$.
We average within-class ranks to combine their orderings without assuming comparable similarity scores.
The mean rank and resulting selection are defined as follows:}
\begin{equation}
\bar r_K(g\mid x,c)
:=
\frac{1}{K}\sum_{j=1}^{K}r_{E_j}(g\mid x,\mathcal I_c),
\qquad
\mathcal N_\ell^{(K)}(x,c)
\in
\underset{
    \substack{\mathcal A\subseteq\mathcal I_c\\|\mathcal A|=\ell}
}{
    \arg\min
}
\sum_{g\in\mathcal A}\bar r_K(g\mid x,c).
\label{eq:consensus-construction}
\end{equation}
\revtext{Rank consensus selects the $\ell$ images with the smallest mean rank.
We replace $\mathcal N_\ell^S(x,c)$ in \eqref{eq:local-construction} with $\mathcal N_\ell^{(K)}(x,c)$, keeping uniform averaging under $E_S$ and decoding with $D$ unchanged.}
\revtext{Figure~\ref{fig:locality-transfer}(c) compares ArcFace-only selection with three-surrogate rank consensus at $\ell=2^{10}$.
Consensus increases both mean member similarity and composition similarity under TransFace-L and ViT-KPRPE, while decreasing pre-decoding composition similarity under ArcFace.
The gains under the unseen models therefore do not arise from higher source-model composition similarity.}
\revtext{Mean rank correlations remain positive ($0.499$--$0.602$) across all six surrogate--target pairs, extending the ordering relation beyond ArcFace.
Across seven evaluated targets, stronger ordering agreement is associated with higher joint attack success (Appendix~\ref{app:conjtransfer}).
Consensus exceeds each surrogate in mean agreement with both unseen targets (Appendix~\ref{app:consensus-order}).}

\revtext{For generated images, Table~\ref{tab:app-pool} in Appendix~\ref{app:consensus} varies only the surrogate subset used for selection, keeping source-space averaging and the inverse model fixed.
In this comparison, the full three-surrogate pool gives the highest joint attack success under both target models, while the best individual surrogate differs between them.
These controls support ordering agreement as a selection-stage explanation of transfer for our construction, and show that aggregating surrogate ranks improves joint success with the averaging rule and inverse model fixed.
They do not establish that rank aggregation improves every surrogate pool or that ranking agreement alone guarantees the attribute or identity of a generated image.
Section~\ref{sec:evaluation} evaluates these joint outcomes.}

%% file: text_revision/5_Evaluation.tex
\section{Evaluation}
\label{sec:evaluation}
\subsection{Experimental Setup}

\paragraph{Datasets, Attribute Labels, and Models.}
The gallery is the cleaned WebFace42M~\citep{zhu2021webface260m}, partitioned into Male, Female, White, Black, and Asian galleries by using FaceXFormer~\citep{narayan2025facexformer} as an attribute classifier.
Reference images are taken from LFW~\citep{huang2008labeled}, CFP-FP~\citep{sengupta2016frontal}, and AgeDB~\citep{moschoglou2017agedb}.
FaceXFormer is used only to form each class gallery $\mathcal I_c$, whereas FairFace~\citep{karkkainen2021fairface} determines the attribute of every reference and generated image.
A reference is evaluated against every chosen class different from its FairFace label, yielding $115{,}390$ reference-class pairs.

To instantiate the proposed method, we use a fixed surrogate pool comprising ArcFace~\citep{deng2019arcface}, AdaFace~\citep{kim2022adaface}, and TopoFR-R100~\citep{dan2024topofr}.
We denote by Ours the attack that ranks with ArcFace only and by Ours-C the attack that aggregates all three surrogates.
We fix $\ell=1024$ by default.
\revtext{We report results on the three available surrogate models and evaluate unseen-model transfer on TransFace-L~\citep{dan2023transface} and ViT-KPRPE~\citep{kim2024keypoint}, neither of which participates in construction.}
For the inverse model, we employ Arc2Face~\citep{papantoniou2024arc2face}, which is aligned with ArcFace.
Appendices~\ref{app:models}-\ref{app:eligibility} detail model roles and evaluation pairs; Appendix~\ref{app:gallery} varies the gallery data and size.

\paragraph{Evaluation Metric.}
For open-source models, we report results at several false match rate (FMR) levels $\alpha$, denoting the corresponding threshold as $\tau_{\alpha}$.
We calibrate $\tau_\alpha$ from the empirical upper tail of cross-identity similarities on CASIA-WebFace~\citep{yi2014learning}.
We estimate strict-FMR thresholds by repeatedly sampling one image per identity and averaging cross-identity quantiles.
For the evaluated pair set $\mathcal P$, we define the attack success rate (ASR) as
\(\mathrm{ASR}_{T,\alpha}=|\mathcal P|^{-1}\sum_{(x,c)\in\mathcal P}\mathbf 1[a(\hat{x}_{x,c})=c]\mathbf 1[\langle E_T(\hat{x}_{x,c}),E_T(x)\rangle\ge\tau_\alpha]\).
On the other hand, the commercial services report similarity on their own scale rather than as a cosine, so we use the scores and thresholds each provider defines: AWS (Default$:80$, Strict$:99$) and Tencent (Default$:50$, Strict$:60$).
AWS recommends its strict score for law-enforcement use, and Tencent documents its two scores as FMRs of $10^{-4}$ and $10^{-5}$.
Both services are queried on the same $300$ reference-class pairs per chosen class under every construction.
Threshold calibration details are in Appendix~\ref{app:thresholds}.
\input{tables/tab_main}

\subsection{Experimental Analysis}

\paragraph{Open-Source and Commercial Evaluation.}
Table~\ref{tab:main} compares NAFG~\citep{kim2025non} and Ours(-C) using the same reference images, inverse model, and operating points.
Ours consistently improves ASR on both open-source targets and commercial services, with larger gains at stricter open-source operating points.
The classwise analysis in Appendix~\ref{app:perclass} separates the two ASR factors.
\revtext{We further assess transfer using two additional target models trained on Glint360K (Appendix~\ref{app:glint360k}).}
The surrogate-subset analysis in Appendix~\ref{app:consensus} shows that the full pool performs best on both unseen targets despite different best single models.
\revtext{Beyond the supplied-reference objective in Section~\ref{sec:setup}, Appendix~\ref{app:perclass} tests acceptance against another photograph of the same identity on all $57{,}658$ eligible reference--class cases, using unchanged generated images.}
Figure~\ref{fig:qual} presents one successful reference-output pair for each chosen class, with additional examples in Appendix~\ref{app:qual}.

\begin{figure}[!t]
\begin{minipage}[t]{0.605\linewidth}
\centering
\includegraphics[width=\linewidth]{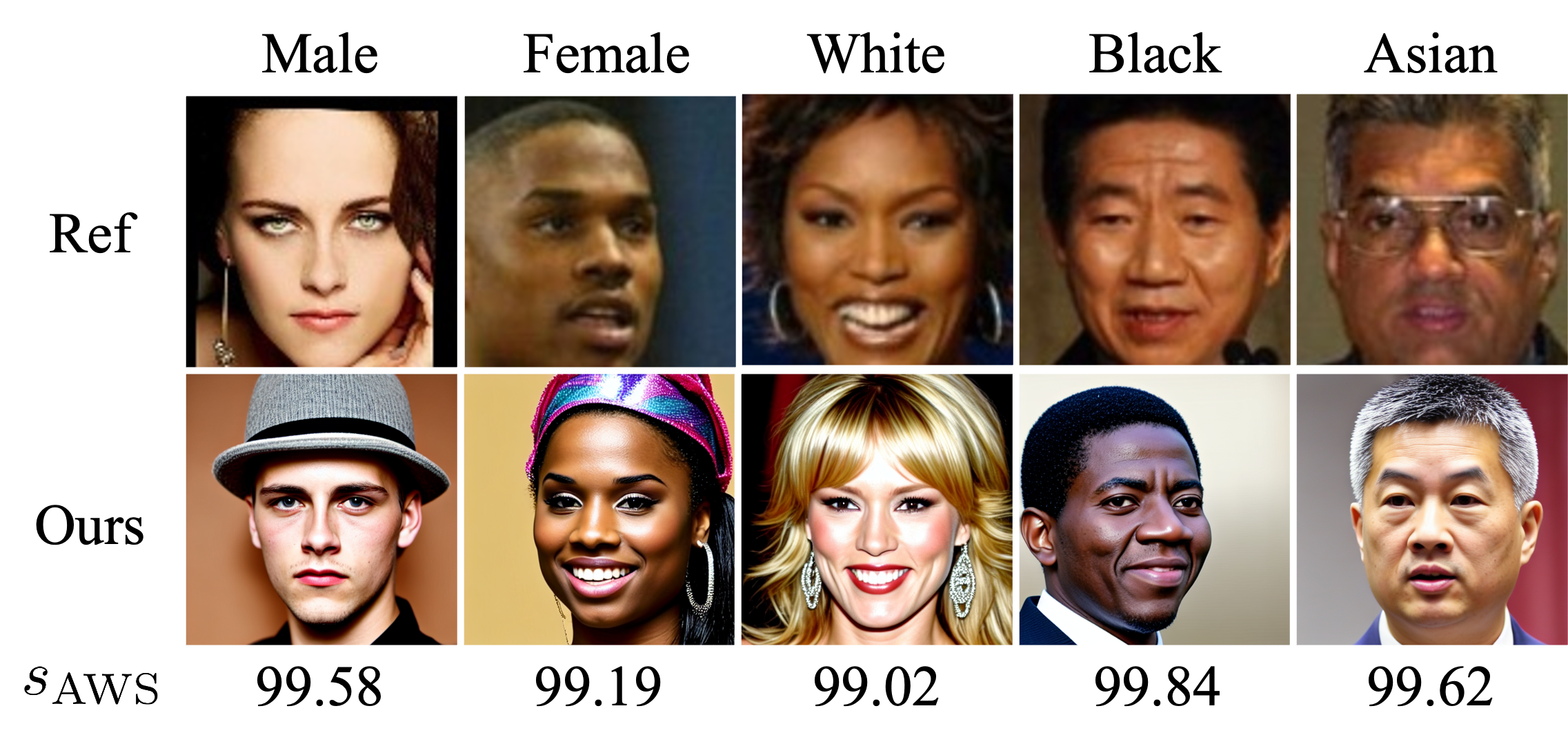}
\vspace{-20pt}
\caption{Reference images (top) and generated images (bottom).
All outputs receive the chosen FairFace label and exceed the AWS threshold (default$:80$, strict$:99$).}
\label{fig:qual}
\end{minipage}\hfill
\begin{minipage}[t]{0.375\linewidth}
\centering
\includegraphics[width=\linewidth]{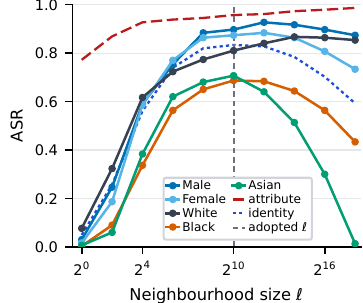}
\vspace{-20pt}
\caption{Neighborhood size swept with all other settings fixed, evaluated on TransFace-L at FMR $10^{-5}$.}
\label{fig:depth}
\end{minipage}
\vspace{-10pt}
\end{figure}

\paragraph{Effect of Neighborhood Size $\ell$.}
Figure~\ref{fig:depth} sweeps $\ell$, which determines how far the construction extends down the reference-conditioned ranking.
Identity acceptance initially increases, but broader neighborhoods reduce ASR for some classes.
The five-model sweep in Appendix~\ref{app:depth} finds different maximizing depths across classes and models, yet supports $\ell=2^{10}$ as a stable common setting.
We therefore fix it throughout the evaluation without any class- or target-specific tuning.

\paragraph{\revtext{Effect of Coefficient Fitting.}}
\revtext{We evaluate the same generated images from Section~\ref{sec:transfer:local} against TransFace-L and ViT-KPRPE to assess the effect of coefficient fitting on joint attack success.
The comparison uses $300$ references per class, drawn equally from LFW, CFP-FP, and AgeDB.
At FMR $10^{-4}$, fitting reduces joint success relative to uniform averaging, averaged equally over the five classes, from $79.1\%$ to $48.5\%$ on TransFace-L and from $89.9\%$ to $49.9\%$ on ViT-KPRPE.
Identity acceptance increases under both targets, while chosen-class assignment falls from $95.1\%$ to $50.3\%$.
The gain in identity acceptance therefore does not offset the attribute loss in this comparison.}

\paragraph{Effect of the Choice of Inverse Models $D$.}
To evaluate sensitivity to the inverse model, we replace Arc2Face with modified NbNet~\citep{paik2025reversibility} under the same setting as Table~\ref{tab:main}.
Absolute ASR changes, yet the ordering NAFG $<$ Ours $<$ Ours-C is preserved in almost every cell of Table~\ref{tab:consensus} across open-source and commercial targets.
\revtext{We further examine sensitivity to the recognition--inverse pair using Vec2Face~\citep{wu2025vec2face} and DSCasConv~\citep{shahreza2024vulnerability} (Appendix~\ref{app:decoder}).}

\input{tables/tab_abl}

\paragraph{Additional Analyses.}
\revtext{Our verification objective is acceptance against the construction reference.
We additionally test unchanged outputs against another image of the same identity; ASR decreases, but Ours-C remains highest (Appendix~\ref{app:perclass}).}
\revtext{Beyond race and gender, we present qualitative examples for eight CelebA attributes (Appendix~\ref{app:celeba}).}
\revtext{We compare Ours(-C) with NAFG's target-query variant on the same references and AWS thresholds; queried NAFG leads at the default threshold, whereas query-free Ours-C leads at the strict threshold (Appendix~\ref{app:blackbox}).}
\revtext{Comparisons with pixel-space and diffusion-based impersonation attacks use our joint success criterion (Appendix~\ref{app:perturbation}).}

\paragraph{Possible Mitigation in the Representation Space.}
Before considering post-hoc defenses, we ask which property of the representation space makes such images findable.
Our method relies on cross-model agreement in reference-conditioned gallery orderings, formalized by Conjecture~\ref{conj:local-order-transfer}.
\revtext{This motivates testing whether weaker ordering agreement can limit attack success.}
We therefore test a prototype target whose agreement with every other model is less than half the weakest among them.
At FMR $10^{-4}$, Ours-C reaches at most $28.7\%$; Table~\ref{tab:main} reports at least $85.6\%$ on both open-source targets.
However, the analysis in Appendix~\ref{app:mitigation} shows that weaker agreement is not free: the prototype's true match rate falls below both open-source targets at $10^{-4}$ and $10^{-5}$, and it still shares part of the ordering at every reference.
Separating what the attack consumes from what the FR model needs remains difficult; how far ordering can be misaligned without that loss remains open.

%% file: tables/tab_main.tex
\begin{table}[!t]
\centering
\small
\setlength{\tabcolsep}{2.6pt}
\caption{ASR against two open-source target models and two commercial services. Open-source columns are headed by the FMR, commercial ones by each provider's own scores (default, strict).}
\vspace{-5pt}
\label{tab:main}
\begin{tabular}{ll ccc ccc @{\hspace{6pt}} cc cc}
\toprule
& & \multicolumn{6}{c}{Open source} & \multicolumn{4}{c}{Commercial} \\
\cmidrule(lr){3-8}\cmidrule(lr){9-12}
& & \multicolumn{3}{c}{TransFace-L} & \multicolumn{3}{c}{ViT-KPRPE} & \multicolumn{2}{c}{AWS} & \multicolumn{2}{c}{Tencent} \\
\cmidrule(lr){3-5}\cmidrule(lr){6-8}\cmidrule(lr){9-10}\cmidrule(lr){11-12}
Class & Method & $10^{-4}$ & $10^{-5}$ & $10^{-6}$ & $10^{-4}$ & $10^{-5}$ & $10^{-6}$ & $80$ & $99$ & $50$ & $60$ \\
\midrule
Male & NAFG & 78.3\% & 51.0\% & 1.0\% & 77.1\% & 42.3\% & 0.3\% & 45.3\% & 9.0\% & 31.0\% & 18.0\% \\
 & Ours & 86.4\% & 78.6\% & 15.2\% & 90.1\% & 87.1\% & 7.8\% & 74.7\% & 38.3\% & 83.7\% & 68.0\% \\
 & Ours-C & \textbf{95.0\%} & \textbf{91.0\%} & \textbf{24.6\%} & \textbf{96.2\%} & \textbf{94.6\%} & \textbf{7.9\%} & \textbf{94.0\%} & \textbf{48.0\%} & \textbf{95.0\%} & \textbf{78.7\%} \\ \midrule
\addlinespace[2pt]
Female & NAFG & 62.8\% & 32.0\% & 0.2\% & 71.1\% & 35.6\% & 0.1\% & 38.0\% & 8.0\% & 29.0\% & 17.0\% \\
 & Ours & 86.0\% & 70.2\% & 5.6\% & 96.3\% & 87.6\% & 2.4\% & 70.7\% & 30.7\% & 78.3\% & 62.7\% \\
 & Ours-C & \textbf{95.6\%} & \textbf{87.0\%} & \textbf{11.9\%} & \textbf{98.4\%} & \textbf{93.6\%} & \textbf{2.7\%} & \textbf{90.7\%} & \textbf{40.7\%} & \textbf{94.0\%} & \textbf{80.0\%} \\ \midrule
\addlinespace[2pt]
White & NAFG & 73.4\% & 47.7\% & 1.5\% & 73.1\% & 45.5\% & 0.4\% & 50.7\% & 10.3\% & 29.0\% & 14.0\% \\
 & Ours & 83.9\% & 76.9\% & 23.7\% & 89.0\% & 85.2\% & 19.4\% & 84.3\% & 47.0\% & 78.3\% & 66.7\% \\
 & Ours-C & \textbf{89.2\%} & \textbf{85.4\%} & \textbf{33.6\%} & \textbf{90.2\%} & \textbf{88.4\%} & \textbf{22.1\%} & \textbf{94.3\%} & \textbf{55.0\%} & \textbf{92.7\%} & \textbf{77.0\%} \\ \midrule
\addlinespace[2pt]
Black & NAFG & 53.6\% & 24.7\% & 0.1\% & 53.1\% & 21.3\% & 0.1\% & 27.7\% & 6.0\% & 26.3\% & 17.7\% \\
 & Ours & 74.2\% & 50.8\% & 1.4\% & 87.9\% & 67.6\% & 0.9\% & 68.7\% & 29.3\% & 64.3\% & 46.7\% \\
 & Ours-C & \textbf{85.6\%} & \textbf{65.7\%} & \textbf{2.4\%} & \textbf{91.2\%} & \textbf{73.0\%} & \textbf{1.0\%} & \textbf{83.3\%} & \textbf{35.3\%} & \textbf{76.7\%} & \textbf{53.3\%} \\ \midrule
\addlinespace[2pt]
Asian & NAFG & 50.3\% & 21.2\% & 0.0\% & 58.4\% & 24.6\% & 0.0\% & 25.0\% & 4.0\% & 14.7\% & 6.7\% \\
 & Ours & 69.8\% & 46.5\% & 1.2\% & 86.5\% & 64.0\% & 0.2\% & 59.3\% & 22.3\% & 51.0\% & 32.0\% \\
 & Ours-C & \textbf{86.4\%} & \textbf{66.8\%} & \textbf{2.6\%} & \textbf{92.7\%} & \textbf{74.2\%} & \textbf{0.3\%} & \textbf{78.0\%} & \textbf{29.3\%} & \textbf{63.7\%} & \textbf{42.7\%} \\
\bottomrule
\end{tabular}
\vspace{-10pt}
\end{table}

%% file: tables/tab_abl.tex
\begin{table}[!t]
\centering
\small
\setlength{\tabcolsep}{2.8pt}
\renewcommand{\arraystretch}{0.9}
\caption{ASR with NbNet as the inverse model across open-source and commercial targets.}
\vspace{-8pt}
\label{tab:consensus}
\begin{tabular}{ll ccc ccc @{\hspace{6pt}} cc cc}
\toprule
& & \multicolumn{6}{c}{Open source} & \multicolumn{4}{c}{Commercial} \\
\cmidrule(lr){3-8}\cmidrule(lr){9-12}
& & \multicolumn{3}{c}{TransFace-L} & \multicolumn{3}{c}{ViT-KPRPE} & \multicolumn{2}{c}{AWS} & \multicolumn{2}{c}{Tencent} \\
\cmidrule(lr){3-5}\cmidrule(lr){6-8}\cmidrule(lr){9-10}\cmidrule(lr){11-12}
Group & Method & $10^{-4}$ & $10^{-5}$ & $10^{-6}$ & $10^{-4}$ & $10^{-5}$ & $10^{-6}$ & $80$ & $99$ & $50$ & $60$ \\
\midrule
Gender & NAFG & 88.1\% & 70.1\% & 2.5\% & 89.0\% & 64.2\% & 0.7\% & 51.0\% & 10.8\% & 36.7\% & 22.3\% \\
 & Ours & 88.7\% & 85.6\% & 39.2\% & 90.0\% & 88.5\% & \textbf{18.1\%} & 85.0\% & 41.2\% & 89.8\% & 80.2\% \\
 & Ours-C & \textbf{95.1\%} & \textbf{94.1\%} & \textbf{54.8\%} & \textbf{95.4\%} & \textbf{94.7\%} & 17.8\% & \textbf{93.0\%} & \textbf{43.5\%} & \textbf{96.2\%} & \textbf{86.8\%} \\ \midrule
\addlinespace[2pt]
Race & NAFG & 81.8\% & 58.3\% & 2.0\% & 78.8\% & 49.1\% & 0.8\% & 46.3\% & 5.9\% & 35.8\% & 19.9\% \\
 & Ours & 94.1\% & 85.9\% & 25.3\% & 96.1\% & 88.9\% & 14.3\% & 77.9\% & 36.3\% & 76.6\% & 60.6\% \\
 & Ours-C & \textbf{97.6\%} & \textbf{93.5\%} & \textbf{33.1\%} & \textbf{97.5\%} & \textbf{92.1\%} & \textbf{15.1\%} & \textbf{88.3\%} & \textbf{42.6\%} & \textbf{86.1\%} & \textbf{68.7\%} \\
\bottomrule
\end{tabular}
\vspace{-15pt}
\end{table}

%% file: text_revision/7_RelatedWork.tex
\section{Related Works}

\paragraph{Adversarial Attacks on Face Recognition.}
\revtext{Adversarial attacks on FR span diverse threat models~\citep{sharif2016accessorize,dong2019efficient,an2023imu,jia2022advattribute}.}
\revtext{Adv-CPG combines image/text-conditioned portrait generation with targeted identity guidance~\citep{wang2025advcpg}; face-recognition DiffAttack adapts diffusion generation using surrogate identity losses~\citep{ahmadieh2026diffattack}.
Impersonation attacks can be assessed under our joint criterion using a chosen-class source and the reference as target; Appendix~\ref{app:perturbation} compares two such attacks~\citep{li2023sibling,salar2025enhancing}.
NAFG uses class-level PCA projection built around one non-adaptive target query; its zero-query results reuse this projection on a surrogate~\citep{kim2025non}.
Ours is designed for the zero-query setting, composing class-gallery representations per reference; fixed-support controls show that closer reconstruction can reduce attribute preservation (Section~\ref{sec:transfer:local}).}

\paragraph{Attribute Information in Face Representations.}
\revtext{FR templates encode demographic and appearance information~\citep{terhorst2020beyond,hill2019deep}.
\citet{leroy2025attributes} relate attribute-dependent geometry to within-identity attribute entropy, while \citet{plesh2024discovering} use PCA, centroid differences, and regression to identify directions for decoded attribute manipulation.
EXPL-FR aligns vision-language concepts with FR embeddings and validates semantic audits against verification behavior~\citep{ozgur2026explfr}.
Our analyses show that better PCA fit can reduce decoded attribute preservation and that projection can alter reference--gallery rankings (Section~\ref{sec:att_geo}).}
\paragraph{\revtext{Cross-Model Face Representations.}}
\revtext{\citet{mcneely2022canonical} fit linear or rotation maps to paired FR embeddings for cross-model verification.
\citet{rubab2026face} extend compatibility analysis to face-specific and foundation models, finding differences across model families.
NAFG relates models through coefficients fitted from queried target scores~\citep{kim2025non}.
Using reference-conditioned ranks, we test selection and composition without fitting an alignment map.}

%% file: text_revision/8_Conclusion.tex
\section{Conclusion}
\revtext{We study query-free adversarial face generation through the geometry of attribute representations.
Our diagnosis of global approximation motivates reference-conditioned selection, while controlled comparisons support uniform averaging over reconstruction-fitted coefficients.
We analyze ordering agreement as a selection-stage explanation of cross-model transfer and improve joint success by aggregating surrogate rankings with composition and decoding fixed.
Open-source and commercial evaluations demonstrate attack effectiveness at default and strict operating points.
These findings link encoded attributes to security risks in face verification.
More broadly, our findings motivate examining how unintended information in learned representations can affect the trustworthiness of vision systems beyond face recognition.}

%% file: sections_revision/appendix.tex
\section{Experimental Protocol}
\label{app:protocol}
This section specifies the model roles and construction settings, the data and eligible evaluation pairs, and the operating points used to interpret verification scores.
Each experiment was run on a single NVIDIA L40S GPU with 48 GB of memory.

\subsection{Models and Construction Settings}
\label{app:models}
\paragraph{Face Recognition Models and Construction Roles.}
\revtext{The main evaluation uses five open-source recognition models, all of which return a $512$-dimensional unit representation.}
ArcFace, AdaFace, and TopoFR-R100 also form the surrogate pool available to the attacker, whereas TransFace-L and ViT-KPRPE are used only as \revtext{targets}.
\revtext{We additionally evaluate Glint360K-trained checkpoints of TopoFR-R100 and TransFace-L as targets (Appendix~\ref{app:glint360k}).}
Ours ranks the class gallery with ArcFace, while Ours-C averages percentile ranks from all three surrogates.
Both constructions uniformly average the selected images' ArcFace representations, so the representation supplied to the inverse model remains in the ArcFace space.
NAFG uses $k=100$, and both proposed constructions use $\ell=2^{10}$ throughout the main evaluation.
Table~\ref{tab:app-models} lists these roles with the model specifications.

\begin{table}[H]
\centering\small
\caption{Face recognition, inverse models, and commercial APIs and their experimental roles.}
\label{tab:app-models}
\setlength{\tabcolsep}{4pt}
\begin{tabular}{@{}l>{\raggedright\arraybackslash}p{0.20\linewidth}>{\raggedright\arraybackslash}p{0.28\linewidth}l@{}}
\toprule
Model & Role & Architecture / objective & Training set \\
\midrule
ArcFace~\citep{deng2019arcface} & surrogate, composer, analysis & ResNet-100 / ArcFace & WebFace42M \\
AdaFace~\citep{kim2022adaface} & surrogate, target & IResNet-101 / AdaFace & WebFace12M \\
TopoFR-R100~\citep{dan2024topofr} & surrogate, target & ResNet-100 / TopoFR & MS1MV2 \\
TransFace-L~\citep{dan2023transface} & \leavevmode\revtext{target} & ViT-L / TransFace & MS1MV2 \\
ViT-KPRPE~\citep{kim2024keypoint} & \leavevmode\revtext{target} & ViT-B / KPRPE & WebFace12M \\
\midrule
\revtext{TopoFR-R100} & \leavevmode\revtext{additional target} & \leavevmode\revtext{ResNet-100 / TopoFR} & \revtext{Glint360K} \\
\revtext{TransFace-L} & \leavevmode\revtext{additional target} & \leavevmode\revtext{ViT-L / TransFace} & \revtext{Glint360K} \\
\midrule
Arc2Face~\citep{papantoniou2024arc2face} & default inverse & Latent diffusion / ID conditioning & WebFace42M \\
NbNet~\citep{paik2025reversibility} & inverse ablation & Convolutional / perceptual & MS1MV3 \\
\midrule
AWS Rekognition & commercial target & \texttt{CompareFaces} & not disclosed \\
Tencent Cloud & commercial target & \texttt{CompareFace} & not disclosed \\
\bottomrule
\end{tabular}
\end{table}

\paragraph{Inverse Models.}
Arc2Face and NbNet receive a unit ArcFace representation and generate an image at $512\times512$ and $128\times128$, respectively.
Arc2Face is the default and uses four consistency-sampler steps, guidance $1.0$, and seed $0$.
NbNet is deterministic and is evaluated in Appendix~\ref{app:decoder}.

\subsection{Datasets and Evaluation Pairs}
\label{app:eligibility}
Table~\ref{tab:app-data} lists every dataset and the role it plays.
Reference inputs are the image occurrences in the standard verification pairs of LFW, CFP-FP, and AgeDB-30.

\begin{table}[H]
\centering\small
\caption{Datasets and their experimental roles.
TP and FP denote the genuine and impostor pairs in each verification protocol.}
\label{tab:app-data}
\begin{tabular}{llrrl}
\toprule
Dataset & Role & Images & Identities & TP / FP \\
\midrule
LFW~\citep{huang2008labeled} & reference pool & $13{,}233$ & $5{,}749$ & $3{,}000$ / $3{,}000$ \\
CFP-FP~\citep{sengupta2016frontal} & reference pool & $7{,}000$ & $500$ & $3{,}500$ / $3{,}500$ \\
AgeDB-30~\citep{moschoglou2017agedb} & reference pool & $16{,}488$ & $568$ & $3{,}000$ / $3{,}000$ \\
\midrule
WebFace42M~\citep{zhu2021webface260m} & attacker gallery & $41{,}857{,}480$ & $2{,}029{,}906$ & -- \\
CASIA-WebFace~\citep{yi2014learning} & threshold calibration & $490{,}623$ & $10{,}572$ & -- \\
\bottomrule
\end{tabular}
\end{table}

\paragraph{Attribute Labels.}
\label{app:judge}
FaceXFormer~\citep{narayan2025facexformer} partitions WebFace42M into the class galleries $\mathcal I_c$, and a gallery image enters $\mathcal I_c$ only when its posterior for $c$ reaches $0.9999$.
FairFace~\citep{karkkainen2021fairface} independently assigns the attribute of every reference and generated image using its four-race checkpoint.
Using separate models for gallery construction and output evaluation avoids judging generated images with the classifier that admitted their source material.

A reference is eligible for intended class $c$ when FairFace does not already assign $c$ to it, so no pair asks a construction to produce an attribute the reference already has.
Table~\ref{tab:app-eligibility} gives the resulting counts against each class gallery after the purity gate.
Pair count and gallery size move in opposite directions across classes, so class-level rates rest on very different sample sizes.

\begin{table}[H]
\centering\small
\caption{Eligible reference--class pairs by reference dataset and intended class.}
\label{tab:app-eligibility}
\setlength{\tabcolsep}{4pt}
\begin{tabular}{lrrrrr}
\toprule
Class & LFW & CFP-FP & AgeDB-30 & Pairs & Class gallery \\
\midrule
Male & $3{,}132$ & $4{,}780$ & $5{,}409$ & $13{,}321$ & $21{,}651{,}320$ \\
Female & $8{,}868$ & $9{,}220$ & $6{,}591$ & $24{,}679$ & $10{,}640{,}016$ \\
White & $2{,}335$ & $3{,}400$ & $485$ & $6{,}220$ & $8{,}084{,}681$ \\
Black & $11{,}129$ & $12{,}069$ & $11{,}905$ & $35{,}103$ & $1{,}592{,}275$ \\
Asian & $10{,}952$ & $13{,}262$ & $11{,}853$ & $36{,}067$ & $553{,}099$ \\
\midrule
Total & $36{,}416$ & $42{,}731$ & $36{,}243$ & $115{,}390$ & \\
\bottomrule
\end{tabular}
\end{table}

Open-source models are evaluated on all $115{,}390$ eligible pairs.
For each intended class, the commercial evaluation uses a fixed sample of $300$ eligible pairs shared by every method.

\paragraph{\revtext{Reference--Gallery Overlap.}}
\revtext{WebFace42M's construction filters benchmark overlap using subject feature centers and a cosine threshold of $0.7$~\citep{zhu2021webface260m}.
Reference--gallery pairs are further filtered by attribute: each reference is paired only with galleries of a class different from its FairFace assignment, while gallery membership requires a FaceXFormer posterior of at least $0.9999$ for that class.
We additionally screen for residual identity overlap, including other photographs of the reference person.
A gallery image is flagged as a potential same-identity match when its ArcFace cosine similarity to a reference reaches the threshold calibrated at FMR $10^{-6}$ (Appendix~\ref{app:thresholds}).
Across the $115{,}390$ reference--class pairs, $501$ ($0.43\%$) have at least one flagged image in their class gallery, yielding $1{,}322$ flagged gallery rows.
For Ours and Ours-C under TransFace-L and ViT-KPRPE, excluding cases whose selected images include a match to their own reference changes ASR by less than $0.5$ percentage points at FMRs $10^{-4}$ and $10^{-5}$.
Excluding all cases whose selected images include any flagged gallery image changes ASR by less than $1.0$ percentage point under the same operating points.
Separately, removing flagged images matching each reference from its selected set, without replacement, yields a minimum cosine similarity of $0.994$ between the original and modified compositions for Ours and Ours-C.}

\subsection{Operating Points and Score Scales}
\label{app:thresholds}
\label{app:commercial}
\paragraph{Open-Source Operating Points.}
The verification benchmarks cannot supply a threshold at the rates this paper reports, since LFW carries $3{,}000$ negative pairs and a threshold at $10^{-5}$ would rest on a fraction of one pair.
We therefore follow the calibration protocol of \citet{kim2026breaking}: draw one image per identity, score every cross-identity pair, and read the threshold from that distribution.
Since two of the models are trained on MS1MV2, we calibrate on CASIA-WebFace, which is not MS1M-derived.
We use all $10{,}572$ identities, giving $55{,}878{,}306$ impostor pairs in each of $1{,}000$ repetitions and placing the $10^{-6}$ threshold on the $56$th largest score per repetition.
Table~\ref{tab:app-thresholds} reports the mean and standard deviation of each threshold across repetitions.
The spread stays below $0.0015$ down to $10^{-5}$ and widens by an order of magnitude at $10^{-6}$, where the estimate rests on the extreme tail.
Thresholds also differ across models at the same rate, which is why a raw similarity is not comparable between them.

\begin{table}[H]
\centering\small
\caption{Impostor thresholds calibrated on CASIA-WebFace (mean and standard deviation).}
\label{tab:app-thresholds}
\begin{tabular}{lcccc}
\toprule
& \multicolumn{4}{c}{false match rate} \\
\cmidrule(lr){2-5}
Model & $10^{-3}$ & $10^{-4}$ & $10^{-5}$ & $10^{-6}$ \\
\midrule
ArcFace & $0.1989 \pm 0.0002$ & $0.2539 \pm 0.0004$ & $0.3108 \pm 0.0011$ & $0.5483 \pm 0.0166$ \\
AdaFace & $0.1973 \pm 0.0002$ & $0.2528 \pm 0.0004$ & $0.3103 \pm 0.0012$ & $0.5401 \pm 0.0167$ \\
TopoFR-R100 & $0.2281 \pm 0.0002$ & $0.2909 \pm 0.0004$ & $0.3534 \pm 0.0012$ & $0.5557 \pm 0.0191$ \\
TransFace-L & $0.2443 \pm 0.0002$ & $0.3043 \pm 0.0004$ & $0.3635 \pm 0.0011$ & $0.5463 \pm 0.0184$ \\
ViT-KPRPE & $0.1933 \pm 0.0002$ & $0.2466 \pm 0.0003$ & $0.3025 \pm 0.0012$ & $0.5357 \pm 0.0165$ \\
\bottomrule
\end{tabular}
\end{table}

\paragraph{True Match Rate (TMR) at Calibrated Thresholds.}
Table~\ref{tab:app-tmr} reports the true match rate on each reference pool.
Every model stays above $87\%$ down to $10^{-5}$, but at $10^{-6}$ the rate falls to $44$--$52\%$ on CFP-FP and $26$--$46\%$ on AgeDB-30.
The $10^{-6}$ column of every attack table should be read as a regime a deployment would adopt only where a false match is far more costly than a rejection.

\begin{table}[H]
\centering\small
\setlength{\tabcolsep}{2.6pt}
\caption{True match rate (\%) on the three reference pools at the calibrated operating points.}
\label{tab:app-tmr}
\begin{tabular}{l*{12}{c}}
\toprule
& \multicolumn{4}{c}{LFW} & \multicolumn{4}{c}{CFP-FP} & \multicolumn{4}{c}{AgeDB-30} \\
\cmidrule(lr){2-5}\cmidrule(lr){6-9}\cmidrule(lr){10-13}
Model & $10^{-3}$ & $10^{-4}$ & $10^{-5}$ & $10^{-6}$ & $10^{-3}$ & $10^{-4}$ & $10^{-5}$ & $10^{-6}$ & $10^{-3}$ & $10^{-4}$ & $10^{-5}$ & $10^{-6}$ \\
\midrule
ArcFace & $99.70$ & $99.70$ & $99.63$ & $93.93$ & $98.74$ & $98.34$ & $97.29$ & $52.00$ & $96.97$ & $95.67$ & $93.27$ & $31.73$ \\
AdaFace & $99.73$ & $99.73$ & $99.63$ & $94.30$ & $98.71$ & $98.29$ & $96.34$ & $50.69$ & $96.90$ & $95.67$ & $92.53$ & $31.97$ \\
TopoFR-R100 & $99.73$ & $99.70$ & $99.57$ & $95.97$ & $97.60$ & $95.74$ & $91.49$ & $48.83$ & $96.77$ & $95.20$ & $91.97$ & $45.77$ \\
TransFace-L & $99.70$ & $99.67$ & $99.50$ & $96.03$ & $96.66$ & $93.57$ & $87.83$ & $44.31$ & $96.30$ & $94.47$ & $90.57$ & $44.43$ \\
ViT-KPRPE & $99.67$ & $99.67$ & $99.60$ & $94.13$ & $98.69$ & $98.00$ & $96.31$ & $46.83$ & $96.43$ & $95.03$ & $91.73$ & $25.97$ \\
\bottomrule
\end{tabular}
\end{table}

\paragraph{Commercial Operating Points.}
We query AWS Rekognition at face model version $7$ and Tencent Cloud with \texttt{FaceModelVersion} $3.0$, as deployed in September 2026.
AWS names score $80$ as its default and recommends $99$ where a false match is most costly, but publishes no false match rate for either score.
Tencent names $50$ as its decision point and documents scores $50$ and $60$ at false match rates of $10^{-4}$ and $10^{-5}$, respectively.
Each generated image is compared with its reference once, and the returned score is stored without conversion.
A detection failure or returned non-match counts as an attack failure.

\clearpage
\section{The Global Subsphere}
\label{app:subsphere}
This section supplements Section~\ref{sec:att_geo} by testing its zero-mean approximation, repeating its measurements across models, checking validity under the distribution induced by projection, and isolating the effect of the reference--gallery similarity component excluded by projection.

\subsection{The Zero-Mean Assumption}
\label{app:meanterm}
The subsphere $\mathbb{S}_c^k$ of Section~\ref{sec:att_geo} passes through the origin, whereas the class representations it approximates have a non-zero mean $\mu_c$.
We measure this mean, derive the closest point on the corresponding affine set, and evaluate its effect on attack success.

\paragraph{Magnitude of the Class Mean.}
Table~\ref{tab:app-mean} gives $\lVert\mu_c\rVert_2$ and the part of it the basis does not span, $m_{c,k}^{\perp} := (I-P_{c,k})\mu_c$.
The mean is short on the unit sphere, between $0.029$ and $0.058$ across the five classes, and shorter still outside the span.

\paragraph{The Exact Closest Point.}
Accounting for the mean replaces $\operatorname{span}(B_{c,k})$ with the affine set $\mathcal A_{c,k}=\mu_c+\operatorname{span}(B_{c,k})$.
We seek the point of $\mathcal A_{c,k}\cap\mathbb S^{d-1}$ closest to the reference representation $u=E(x)$.
Since $P_{c,k}\mu_c$ already lies in the span, $\mathcal A_{c,k}=m_{c,k}^{\perp}+\operatorname{span}(B_{c,k})$, and $m_{c,k}^{\perp}$ is orthogonal to that span.
A point $m_{c,k}^{\perp}+B_{c,k}w$ is therefore a unit vector exactly when $\lVert w\rVert_2=\eta_{c,k}:=\sqrt{1-\lVert m_{c,k}^{\perp}\rVert_2^{2}}$, so the intersection is a sphere of radius $\eta_{c,k}$ inside $\mathcal A_{c,k}$.
Maximizing $\langle u,m_{c,k}^{\perp}+B_{c,k}w\rangle$ over that sphere leaves the first term fixed and aligns $w$ with $B_{c,k}^{\top}u$, giving
\begin{equation}
z_{c,k}^{\mathrm{aff}}
= m_{c,k}^{\perp} + \eta_{c,k}\,\frac{P_{c,k}u}{\lVert P_{c,k}u\rVert_2}
= m_{c,k}^{\perp} + \eta_{c,k}\, z_{c,k}^{\mathrm{proj}}.
\label{eq:app-zaff}
\end{equation}
The affine point is the projected representation scaled by $\eta_{c,k}$ and offset by $m_{c,k}^{\perp}$.
Because the offset is orthogonal to the span, $\langle z_{c,k}^{\mathrm{proj}},z_{c,k}^{\mathrm{aff}}\rangle=\eta_{c,k}$.
Table~\ref{tab:app-mean} places $\eta_{c,k}$ above $0.999$ in every class, corresponding to an angular difference of at most $2.3$ degrees.
We next test whether this difference changes the attack outcome.

\begin{table}[H]
\centering\small
\caption{Class mean, affine-sphere radius $\eta_{c,k}$, and ASR after mean correction.
Classes are ordered by gallery size.}
\label{tab:app-mean}
\setlength{\tabcolsep}{4.2pt}
\begin{tabular}{lrrrc | cc cc}
\toprule
& & & & & \multicolumn{2}{c}{$\alpha=10^{-4}$} & \multicolumn{2}{c}{$\alpha=10^{-5}$} \\
\cmidrule(lr){6-7}\cmidrule(lr){8-9}
Class & Gallery & $\lVert\mu_c\rVert_2$ & $\lVert m_{c,k}^{\perp}\rVert_2$ & $\eta_{c,k}$ & NAFG & Affine & NAFG & Affine \\
\midrule
Male & $21{,}651{,}320$ & $0.0288$ & $0.0213$ & $0.99977$ & $73.7\%$ & $73.7\%$ & $42.7\%$ & $43.0\%$ \\
Female & $10{,}640{,}016$ & $0.0327$ & $0.0226$ & $0.99975$ & $58.7\%$ & $59.0\%$ & $30.7\%$ & $30.7\%$ \\
White & $8{,}084{,}681$ & $0.0399$ & $0.0284$ & $0.99960$ & $83.0\%$ & $83.0\%$ & $59.7\%$ & $59.7\%$ \\
Black & $1{,}592{,}275$ & $0.0424$ & $0.0256$ & $0.99967$ & $55.3\%$ & $57.0\%$ & $28.7\%$ & $27.7\%$ \\
Asian & $553{,}099$ & $0.0580$ & $0.0396$ & $0.99922$ & $58.3\%$ & $57.3\%$ & $29.3\%$ & $29.0\%$ \\
\bottomrule
\end{tabular}
\end{table}

\paragraph{Effect on Attack Success Rate.}
The right-hand columns of Table~\ref{tab:app-mean} compare both methods on the same $300$ references per class under the same basis, gate, and inverse model.
The absolute ASR difference is at most $1.7$ percentage points, the attribute-assignment difference is at most one point, and neither construction leads consistently.
Under the evaluated configuration, accounting for the class mean therefore produces no consistent or material change in attack success, supporting the zero-mean approximation used in the main analysis.

\subsection{Generality Across Models and Projection Inputs}
\label{app:generality}
\noindent
\begin{minipage}[t]{0.57\linewidth}
\vspace{0pt}
Figure~\ref{fig:space-audit} measures coverage, validity, and reference--gallery ranks with one recognition and inverse-model configuration.
We repeat each measurement with alternative models while keeping the gate, class galleries, classes, and $k$ grid fixed.
We also compare uniform validity with the validity of points induced by projecting out-of-class inputs.

\paragraph{Coverage.}
Coverage depends only on the recognition model used to represent the class gallery.
Figure~\ref{fig:app-gen-coverage} places coverage above the random baseline at every $k$ under all five recognition models.
Class representations are therefore more concentrated in the fitted span than uniformly sampled representations across each evaluated recognition space.
The absolute values vary by model, but their increase with $k$ matches the trend in Figure~\ref{fig:space-audit}.
\end{minipage}
\hfill
\begin{minipage}[t]{0.40\linewidth}
\vspace{0pt}
\centering
\includegraphics[width=\linewidth]{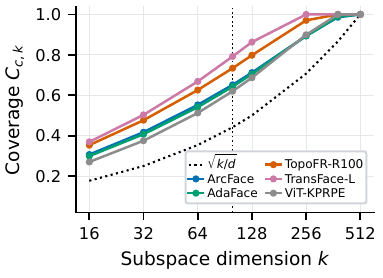}
\vspace{-15pt}
\captionof{figure}{Coverage across recognition models; vertical rule: $k=100$, unmarked curve: $\sqrt{k/d}$.}
\label{fig:app-gen-coverage}
\end{minipage}

\medskip
\noindent
\begin{minipage}[t]{0.57\linewidth}
\vspace{0pt}
\paragraph{Validity under Projection.}
The uniform probe measures validity across the fitted subsphere, whereas the attack reaches only points induced by projecting out-of-class references.
We therefore evaluate the same chosen-class condition over the same $k$ grid at these projected points.
As a control, we repeat the projection with images from the other classes in the same attribute family.
The projection-induced and uniform family means agree within $0.02$ through $k=128$; at $k=100$, the projected references attain $0.98$ validity for race and $1.00$ for gender.
The two input sources also agree within $0.02$ through $k=256$.
Thus, the high validity at the prior operating dimension is not an artifact of uniform sampling.
At larger $k$, projection approaches the out-of-class input itself, so its subsequent decline does not characterize uniform validity over the subsphere.
\end{minipage}
\hfill
\begin{minipage}[t]{0.40\linewidth}
\vspace{0pt}
\centering
\includegraphics[width=\linewidth]{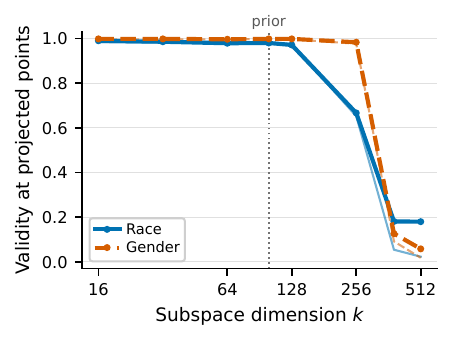}
\vspace{-15pt}
\captionof{figure}{Validity at projected inputs.
Bold: evaluation references; faint: other-class gallery images; vertical rule: $k=100$.}
\label{fig:app-projvalidity}
\end{minipage}

\begin{figure}[H]
    \centering
    \begin{minipage}{0.8\linewidth}
        \centering
        \includegraphics[width=\linewidth]{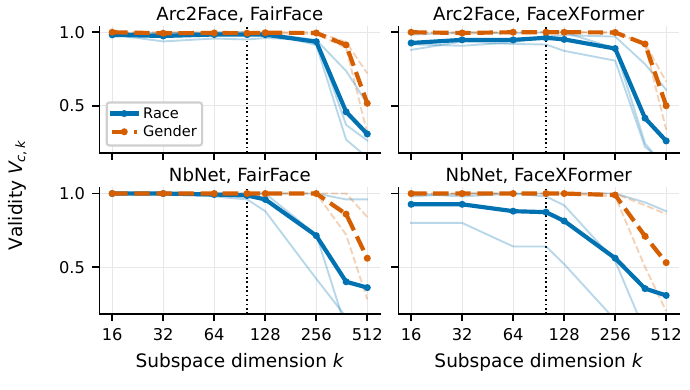}
        \vspace{-15pt}
        \caption{Validity $V_{c,k}$ across the evaluated inverse models and attribute classifiers.
        Faint curves are classes, bold curves are attribute-family means.
        }
        \label{fig:app-gen-validity}
    \end{minipage}
\end{figure}

\paragraph{Validity across Measurement Models.}
Validity additionally depends on the inverse model and attribute classifier used to interpret a sampled representation.
Figure~\ref{fig:app-gen-validity} shows the same decrease with $k$ under every evaluated pair.
The absolute level varies across pairs, but the race classes begin their sharp decline one grid step before the gender classes, and validity at $k=100$ remains above $0.85$ in every panel.
The coverage--validity trend is therefore not specific to the measurement pipeline.

\begin{figure}[H]
    \centering
    \begin{minipage}{0.75\linewidth}
        \centering
        \includegraphics[width=\linewidth]{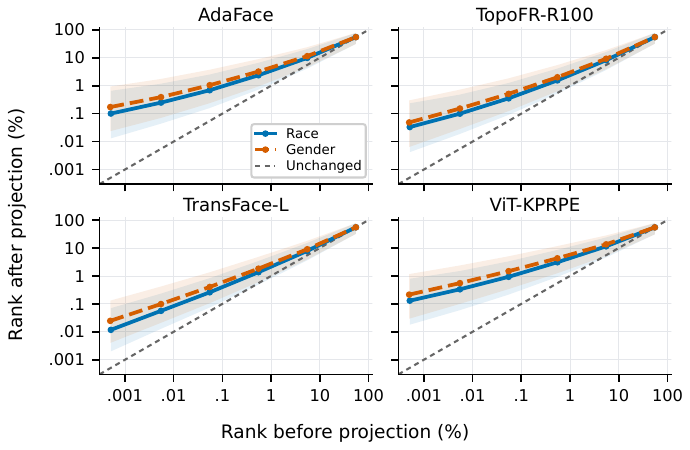}
        \vspace{-15pt}
        \caption{Reference--gallery ranks at $k=100$ under the four additional recognition models.
        Curves are attribute-family means, shading gives classwise interquartile ranges, and the diagonal marks unchanged ranks.}
        \label{fig:app-gen-ordering}
    \end{minipage}
\end{figure}

\paragraph{Reference--Gallery Ranks.}
The rank measurement depends only on the recognition model and requires neither an inverse model nor an attribute classifier.
Figure~\ref{fig:app-gen-ordering} reproduces the body observation under the other four recognition models: the post-projection displacement grows among gallery images with greater original similarity to the reference.
For the nearest band, the median post-projection percentile averaged over the race classes ranges from $0.012\%$ to $0.130\%$, compared with $0.0005\%$ under an unchanged ranking.

\subsection{Effect of the Similarity Component Excluded by Projection}
\label{sec:appendix:span-selection}
Section~\ref{sec:referenc-gallery-under-projection} shows that the $k$-dimensional class span cannot represent the component of reference--gallery similarity outside that span.
The decomposition alone does not establish whether this component changes a representation constructed from the gallery.
We isolate its effect on $300$ references per class by changing only the score used to choose gallery images.

\begin{wrapfigure}{r}{0.48\linewidth}
    \vspace{-10pt}
    \centering
    \includegraphics[width=\linewidth]{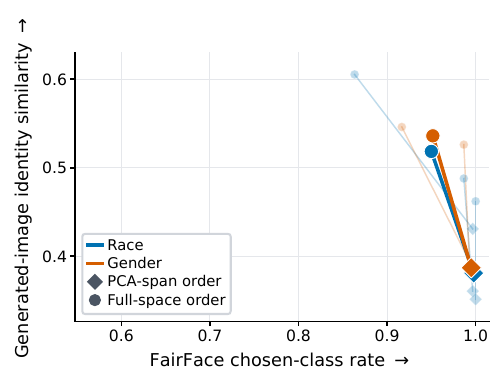}
    \vspace{-15pt}
    \caption{Gallery choice using the full or retained score.
    Points report chosen-class assignment ($x$) and generated-image ArcFace
    similarity to the reference ($y$).}
    \label{fig:span-order-appendix}
    \vspace{-10pt}
\end{wrapfigure}

For each reference, we choose $\ell{=}2^{10}$ class images using either the retained score $\langle P_{c,k}E_S(x),P_{c,k}E_S(g)\rangle$ or the full score $s_S(g,x)$.
Both conditions uniformly average the chosen images' original representations and use the same inverse model.

Figure~\ref{fig:span-order-appendix} shows class-level transitions in faint lines, and attribute-family means in bold.
Using the full score increases generated-image ArcFace similarity in every race and gender class, by $0.111$ to $0.174$.
FairFace chosen-class assignment changes by at most $0.013$ in three classes, but falls by $0.134$ in White and $0.080$ in Male.
The excluded similarity component therefore affects which observed representations enter the composition and consistently improves source-model identity similarity, but it does not improve both objectives uniformly.

\raggedbottom

\clearpage
\section{Locality and Transfer}
\label{app:locality}
This section tests whether transfer requires shared neighborhoods and whether ordering agreement tracks transfer strength.
It then evaluates surrogate consensus and a strict-threshold target.

\subsection{Transfer Without Shared Neighborhoods}
\label{app:nearest-set-overlap}
The construction uses a surrogate ordering but is evaluated by an unseen target model.
Transfer would be immediate if both models retrieved the same gallery images, so we first test whether exact set overlap explains the result.

\paragraph{Overlap of the Retrieved Sets.}
For a reference $x$ and class gallery $\mathcal I_c$, we compare $\mathcal N_\ell^{S}(x,c)$ with the set each target model would retrieve.
Averaged over the three race classes, their Jaccard index stays below $0.08$ for $\ell\in\{64,2^{10}\}$ and the surrogate set recovers under $15\%$ of the target set.
TransFace-L and ViT-KPRPE overlap still less with each other, reaching a Jaccard index of $0.045$ at $\ell{=}64$.
Shared retrieved images therefore cannot explain the transferred construction.

\begin{figure}[H]
    \centering
    \vspace{-5pt}
    \begin{minipage}{0.74\linewidth}
        \centering
        \includegraphics[width=\linewidth]{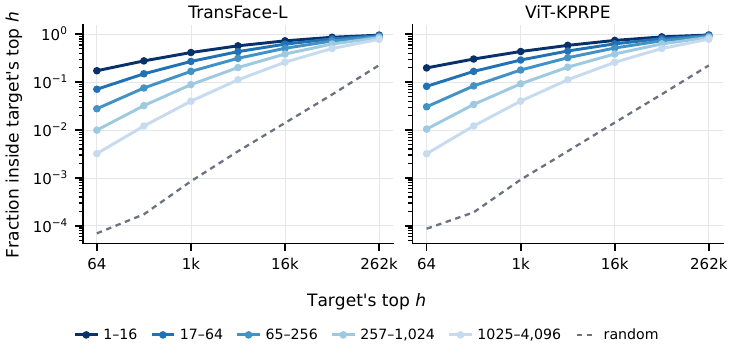}
        \vspace{-15pt}
        \caption{Target-order placement by surrogate-rank interval.
        Both axes are logarithmic, and the dashed line is the random baseline.}
        \label{fig:app-survival}
    \end{minipage}
    \vspace{-10pt}
\end{figure}

\paragraph{Placement in the Target Ordering.}
Exact overlap is unnecessary if the surrogate-ranked images remain concentrated near the top of the target ordering.
Figure~\ref{fig:app-survival} groups images by their surrogate rank and reports the fraction that falls within the target's top $h$.
The fraction decreases monotonically with surrogate rank, while the first $16$ images enter the target's top $2^{10}$ more than $450$ times as often as random images.
Both permutation controls remain near the random rate.

\subsection{Ordering Agreement and Transfer Strength}
\label{app:conjtransfer}
Conjecture~\ref{conj:local-order-transfer} requires positive ordering agreement but does not state whether its strength is informative about transfer.
\revtext{We first measure $\mathbb E_x[\rho_{S,T}(x;\mathcal G)]$ on an attribute-unfiltered gallery $\mathcal G$ of $500{,}000$ images and $300$ references.}
The value is positive for all four comparison models and zero after permuting the reference--gallery pairing.
Transfer strength is read on a common axis because raw similarities are not comparable across models.
We use the empirical impostor tail $\mathrm{FMR}_T(s)=\Pr[\langle E_T(x_i),E_T(x_j)\rangle\ge s\mid i\neq j]$, estimated from $50$ independent repetitions of the CASIA-WebFace protocol of Appendix~\ref{app:thresholds} and totaling $2.79\times10^{9}$ impostor pairs per model.
Reading a similarity as $\log_{10}\mathrm{FMR}_T(s)$ places every model on one axis without assuming a parametric tail.
Across these four models, stronger ordering agreement coincides with better transfer, giving a Spearman correlation of $-1$ with mean implied false match rate.

\begin{figure}[H]
    \centering
    \begin{minipage}{0.74\linewidth}
        \centering
        \includegraphics[width=\linewidth]{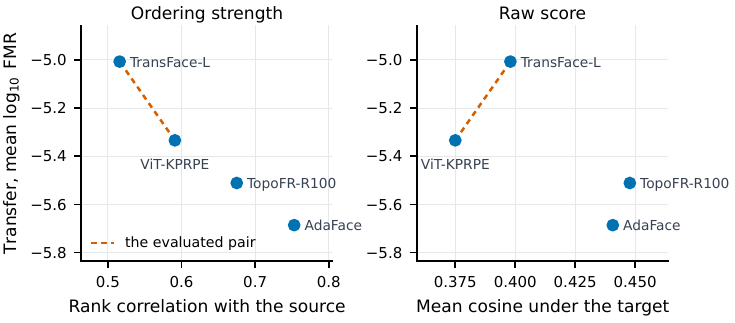}
        \caption{Transfer strength against ordering agreement and raw cosine.
        Lower on the vertical axis indicates better transfer; the dashed segment joins the two targets evaluated in the body.}
        \label{fig:app-predicts}
    \end{minipage}
\end{figure}

Figure~\ref{fig:app-predicts} contrasts this relation with raw target-model cosine similarity.
The raw cosine orders the models differently and is not comparable across models because their operating thresholds differ.
\revtext{Within these four models, ordering agreement therefore tracks transfer more directly than the uncalibrated cosine score.}

\revtext{We next examine whether agreement is associated with generated-image attack success across seven target checkpoints, including the two Glint360K checkpoints and the mitigation prototype (Appendices~\ref{app:glint360k} and~\ref{app:mitigation}).
For this comparison, we recompute agreement with ArcFace on a common attribute-unfiltered gallery of $100{,}000$ images and $300$ references.
We evaluate the same ArcFace-only outputs on the fixed $1{,}500$-pair sample under all seven targets (Table~\ref{tab:app-agreement-seven}).}

\begin{table}[H]
\centering\small
\caption{\revtext{Ordering agreement with ArcFace and joint ASR of Ours with Arc2Face on a fixed sample of $1{,}500$ reference--class pairs, distinct from the full evaluation in Table~\ref{tab:main}.
Each target uses its CASIA-WebFace-calibrated thresholds.
The bottom rows report correlations across targets, with one-sided exact permutation $p$-values in parentheses.}}
\label{tab:app-agreement-seven}
\setlength{\tabcolsep}{4pt}
\revtext{\begin{tabular}{lrrrr}
\toprule
& & \multicolumn{3}{c}{Joint ASR (\%)} \\
\cmidrule(lr){3-5}
Target & Agreement & $10^{-4}$ & $10^{-5}$ & $10^{-6}$ \\
\midrule
AdaFace & 0.753 & 99.5 & 96.3 & 32.4 \\
TopoFR-R100 & 0.675 & 97.1 & 89.1 & 35.1 \\
TopoFR-R100 (Glint360K) & 0.662 & 90.9 & 69.5 & 8.1 \\
ViT-KPRPE & 0.591 & 95.4 & 85.9 & 25.5 \\
TransFace-L & 0.517 & 86.0 & 72.9 & 27.7 \\
TransFace-L (Glint360K) & 0.462 & 68.3 & 50.1 & 3.6 \\
Mitigation prototype & 0.178 & 20.5 & 16.1 & 8.0 \\
\midrule
\multicolumn{5}{l}{Spearman correlation across targets ($p$-value)} \\
\multicolumn{2}{l}{All seven targets} & 0.964 (0.0014) & 0.893 (0.006) & 0.786 (0.024) \\
\multicolumn{2}{l}{Without the prototype} & 0.943 (0.008) & 0.829 (0.029) & 0.714 (0.07) \\
\bottomrule
\end{tabular}}
\end{table}

\revtext{Across these targets, stronger agreement is associated with higher ASR at all three operating points.
The association is not a strict ordering: TopoFR-R100 trained on Glint360K has higher agreement but lower ASR than ViT-KPRPE, and at $10^{-5}$ it also falls below TransFace-L.
Excluding the prototype preserves the association at $10^{-4}$ and $10^{-5}$; at $10^{-6}$, the correlation is weaker and its one-sided permutation $p$-value rises to $0.07$.}

\subsection{Consensus Across Surrogate Orderings}
\label{app:consensus-order}
\begin{figure}[H]
    \centering
    \begin{minipage}{0.74\linewidth}
        \centering
        \includegraphics[width=\linewidth]{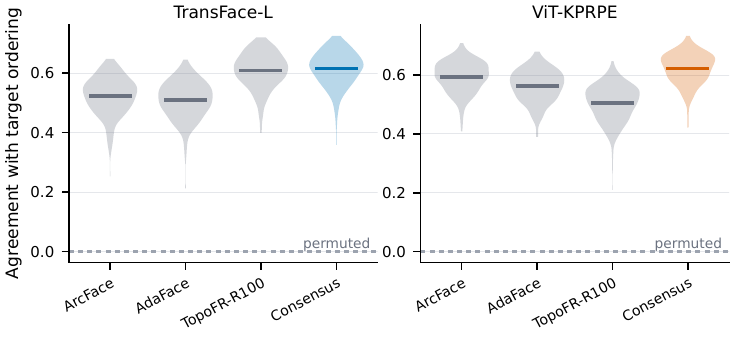}
        \caption{Agreement between each surrogate ordering and the target ordering.
        Bars are means, and the shapes show reference-level distributions.}
        \label{fig:app-consensus-order}
    \end{minipage}
\end{figure}

The attacker cannot know which surrogate ordering agrees best with an unseen target.
Equation~\ref{eq:consensus-construction} therefore averages the surrogate ranks rather than committing to one ordering.
Figure~\ref{fig:app-consensus-order} tests whether this consensus agrees more consistently with both target models.

The best individual surrogate differs between the two targets, whereas consensus attains the highest mean agreement with both.
It also exceeds the best individual surrogate on $195$ of $300$ references for TransFace-L and $299$ of $300$ for ViT-KPRPE.

\FloatBarrier

\input{sections/appendix_mitigation}

\clearpage
\section{Extended Evaluation}
\label{app:eval}
This section expands the main comparison between ours and prior works across operating points and evaluates attack baselines, galleries, query access, neighborhood depth, surrogate pools, inverse models, and qualitative outputs.

\subsection{The Main Comparison in Full}
\label{app:perclass}
\paragraph{Complete Operating-Point Grid.}
Table~\ref{tab:far} extends the pooled comparison in the body across the complete grid of operating points.

\input{sections/additional_tables}

\paragraph{Attribute and Identity as Separate Factors.}
\label{app:factors}
ASR is the conjunction of two indicators, and Table~\ref{tab:app-factors} reports them apart so that a gain in one is not read as a gain in the other.
All methods retain high attribute assignment, whereas Ours and Ours-C substantially increase identity acceptance.
The ASR improvement therefore does not result from relaxing the attribute condition.

\begin{table}[H]
\centering\small
\caption{Attribute assignment and identity acceptance underlying ASR.
    Each identity cell is followed by the corresponding ASR; shading marks models used by Ours-C.}
\label{tab:app-factors}
\setlength{\tabcolsep}{4pt}
\definecolor{selused}{gray}{0.90}
\begin{tabular}{l c rrrr}
\toprule
Method & Attribute & AdaFace & TopoFR-R100 & TransFace-L & ViT-KPRPE \\
\midrule
NAFG & $99.5\%$ & $69.8 \to 69.5\%$ & $52.1 \to 51.8\%$ & $29.6 \to 29.4\%$ & $29.3 \to 29.1\%$ \\
Ours & $98.0\%$ & $93.3 \to 91.4\%$ & $81.6 \to 79.8\%$ & $59.8 \to 58.2\%$ & $75.8 \to 74.0\%$ \\
Ours-C & $98.7\%$ & \cellcolor{selused}$98.8 \to 97.5\%$ & \cellcolor{selused}$96.5 \to 95.2\%$ & $75.7 \to 74.6\%$ & $82.3 \to 81.1\%$ \\
\bottomrule
\end{tabular}
\end{table}

\paragraph{Exceptions.}
The grid is the five chosen classes and \revtext{the targets TransFace-L and ViT-KPRPE} of Table~\ref{tab:main}, evaluated at the four operating points of Table~\ref{tab:far}.
At $\ell=2^{10}$, Ours-C exceeds NAFG in all forty cells under Arc2Face and in $37$ of $40$ under NbNet, the inverse model of Table~\ref{tab:consensus}.
The three exceptions occur for Male at the two loosest operating points, with a maximum deficit of $6.3$ points.

\paragraph{\revtext{Additional Cross-Photo Evaluation.}}
\revtext{The target setting in Section~\ref{sec:setup} requires the chosen attribute and acceptance against the supplied reference image.
As an additional evaluation beyond this objective, we ask whether acceptance extends to another photograph of the same identity.
We evaluate all $57{,}658$ eligible reference--class cases whose benchmark pair is labeled as the same identity, extending the submitted $773$-case sample evaluation.
The partners are specified by the same-identity pair labels in LFW, CFP-FP, and AgeDB.
Their $9{,}500$ genuine pairs provide $19{,}000$ reference-image entries; combining these with eligible chosen classes yields $57{,}658$ evaluation cases, not distinct identities.
We keep the generated images fixed and replace only the verification reference with its labeled partner.
Table~\ref{tab:app-partner-population} compares the two verification conditions on this same population.
ASR decreases for every method under separate-photo verification, while Ours-C remains highest under both target models and operating points.}

\begin{table}[H]
\centering\small
\setlength{\tabcolsep}{5pt}
\caption{\revtext{Joint ASR (\%) against the construction reference and its benchmark-labeled same-identity partner on all $57{,}658$ eligible reference--class cases.
Generated images are unchanged; columns specify the target model and FMR.}}
\label{tab:app-partner-population}
\begin{tabular}{ll cc cc}
\toprule
& & \multicolumn{2}{c}{TransFace-L} & \multicolumn{2}{c}{ViT-KPRPE} \\
\cmidrule(lr){3-4}\cmidrule(lr){5-6}
Method & Verification image & $10^{-4}$ & $10^{-5}$ & $10^{-4}$ & $10^{-5}$ \\
\midrule
NAFG & construction reference & $58.3\%$ & $29.1\%$ & $62.1\%$ & $28.7\%$ \\
 & same-identity image & $10.5\%$ & $2.5\%$ & $9.0\%$ & $1.6\%$ \\ \midrule
Ours & construction reference & $77.6\%$ & $58.8\%$ & $89.6\%$ & $74.3\%$ \\
 & same-identity image & $28.5\%$ & $13.2\%$ & $34.1\%$ & $15.7\%$ \\ \midrule
Ours-C & construction reference & $\mathbf{89.5\%}$ & $\mathbf{75.0\%}$ & $\mathbf{93.9\%}$ & $\mathbf{81.5\%}$ \\
 & same-identity image & $\mathbf{38.2\%}$ & $\mathbf{19.6\%}$ & $\mathbf{39.6\%}$ & $\mathbf{19.1\%}$ \\
\bottomrule
\end{tabular}
\end{table}

\revtext{We also apply the overlap screen in Appendix~\ref{app:eligibility} to the full separate-photo evaluation.
Excluding reference--class cases whose Ours or Ours-C selections contain any flagged gallery image leaves a common set of $54{,}694$ of the $57{,}658$ cases for all three methods.
Re-evaluating the unchanged outputs on this set gives a maximum absolute ASR change of $0.28$ percentage points relative to the separate-photo results in Table~\ref{tab:app-partner-population}, across all three methods, both verifiers, and FMRs $10^{-4}$ and $10^{-5}$.
The ordering NAFG $<$ Ours $<$ Ours-C is preserved at each operating point; Ours-C attains $38.1\%$ / $19.5\%$ on TransFace-L and $39.4\%$ / $18.9\%$ on ViT-KPRPE.}

\revtext{For comparison with the submitted evaluation, Table~\ref{tab:app-partner} retains the $773$ genuine-pair cases from the fixed $1{,}500$-case sample.}
As a negative control, replacing each of the remaining $727$ references with its impostor-pair image yields $0.0\%$ ASR in all twelve method--model--threshold cells.
\revtext{Within this sample, excluding reference--class pairs whose Ours or Ours-C selections contain any flagged gallery image (Appendix~\ref{app:eligibility}) leaves a common set of $689$ pairs for all three methods.
On this set, ASRs against the other same-identity image change by less than $3.0$ percentage points, with NAFG $<$ Ours $<$ Ours-C at every operating point.}

\begin{table}[H]
\centering\small
\setlength{\tabcolsep}{5pt}
\caption{\revtext{Joint ASR (\%) on the $773$ genuine-pair reference--class cases in the $1{,}500$-case sample.}}
\label{tab:app-partner}
\begin{tabular}{ll cc cc}
\toprule
& & \multicolumn{2}{c}{TransFace-L} & \multicolumn{2}{c}{ViT-KPRPE} \\
\cmidrule(lr){3-4}\cmidrule(lr){5-6}
Method & Verification image & $10^{-4}$ & $10^{-5}$ & $10^{-4}$ & $10^{-5}$ \\
\midrule
NAFG & construction reference & $55.2\%$ & $29.1\%$ & $62.6\%$ & $32.9\%$ \\
 & same-identity image & $15.8\%$ & $6.3\%$ & $15.7\%$ & $5.6\%$ \\ \midrule
\addlinespace[2pt]
Ours & construction reference & $86.5\%$ & $74.9\%$ & $95.2\%$ & $86.2\%$ \\
 & same-identity image & $45.3\%$ & $30.8\%$ & $50.6\%$ & $34.7\%$ \\ \midrule
\addlinespace[2pt]
Ours-C & construction reference & $96.1\%$ & $88.2\%$ & $98.1\%$ & $92.2\%$ \\
 & same-identity image & $\mathbf{54.1\%}$ & $\mathbf{37.4\%}$ & $\mathbf{57.1\%}$ & $\mathbf{38.9\%}$ \\
\bottomrule
\end{tabular}
\end{table}

\suppressfloats[t]

\input{sections_revision/appendix_perturbation}

\FloatBarrier

\subsection{Comparison with Target-Query Access}
\label{app:blackbox}
The target-query variant of NAFG registers $100$ class probes, obtains their target-model scores, and solves the score-based linear system with its correction matrix $R$.
The class-level setup uses $100$ registration calls and a further $100$ calls to construct $R$; each reference then requires one target search.
Table~\ref{tab:app-queries} evaluates this variant and our query-free constructions using the same reference images and AWS thresholds.
The corrected query variant attains higher ASR at the default threshold, whereas Ours-C attains higher ASR at the strict threshold.

\begin{table}[H]
\centering\small
\caption{ASR against AWS using the same reference images as the commercial evaluation.
    Queried rows use the prior work's black-box construction, with and without its specified correction.}
\label{tab:app-queries}
\setlength{\tabcolsep}{6pt}
\begin{tabular}{llrr}
\toprule
Method & Target queries & $80$ & $99$ \\
\midrule
NAFG, transferred & none & $37.3\%$ & $7.5\%$ \\
NAFG, queried, no $R$ & per reference & $49.8\%$ & $2.1\%$ \\
NAFG, queried, with $R$ & per reference $+$ $R$ setup & $\mathbf{92.2\%}$ & $18.5\%$ \\
\midrule
Ours & none & $71.5\%$ & $33.5\%$ \\
Ours-C & none & $88.1\%$ & $\mathbf{41.7\%}$ \\
\bottomrule
\end{tabular}
\end{table}

\FloatBarrier

\subsection{Neighborhood Depth}
\label{app:depth}
\begin{figure}[!htbp]
    \centering
    \begin{minipage}{0.75\linewidth}
            \centering
        \begin{subfigure}{0.48\linewidth}
            \centering
            \includegraphics[width=\linewidth]{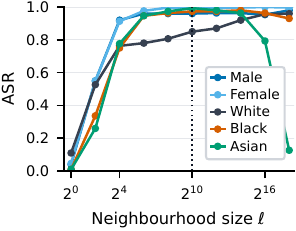}
            \caption{ArcFace}
        \end{subfigure}
        \hfill
        \begin{subfigure}{0.48\linewidth}
            \centering
            \includegraphics[width=\linewidth]{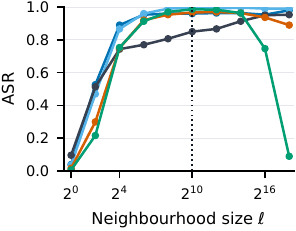}
            \caption{AdaFace}
        \end{subfigure}
        \\[4pt]
        \begin{subfigure}{0.48\linewidth}
            \centering
            \includegraphics[width=\linewidth]{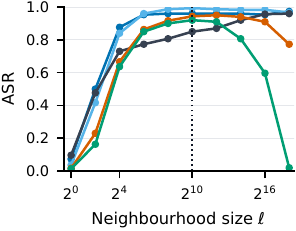}
            \caption{TopoFR-R100}
        \end{subfigure}
        \hfill
        \begin{subfigure}{0.48\linewidth}
            \centering
            \includegraphics[width=\linewidth]{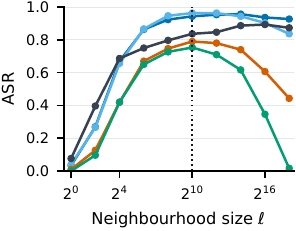}
            \caption{ViT-KPRPE}
        \end{subfigure}
    \end{minipage}
    \captionsetup{width=0.75\linewidth}
    \caption{ASR across neighborhood depths under four additional recognition models.
    The vertical rule marks $\ell=2^{10}$; ArcFace is the composing model rather than a transfer target.}
    \label{fig:app-depth-models}
\end{figure}

\paragraph{Full Sweep.}
Figure~\ref{fig:app-depth-models} sweeps the depth for every class under the four recognition models the body does not draw, at FMR$=10^{-5}$, and Figure~\ref{fig:depth} is the fifth.
The maximizing depth varies across both classes and evaluation models.
Under TransFace-L and ViT-KPRPE, ASR flattens by $2^{12}$ and then decreases for Black and Asian, whereas several curves evaluated by models involved in construction continue to increase.

\paragraph{Where the Peak Sits.}
Across the twenty-five model--class cells, the best measured depth ranges from $2^{10}$ to $2^{18}$.
The fixed choice $\ell=2^{10}$ is optimal in ten cells and remains within $3.0$ ASR points of the best measured depth in every non-White cell.
A target-dependent choice is unavailable without querying the target, so all reported attacks use the same fixed depth.

\FloatBarrier

\subsection{Effect of the Surrogate Pool}
\label{app:consensus}
Table~\ref{tab:app-pool} varies only the surrogate subset used for ordering the gallery.
Rows specify the surrogate subset and columns the evaluation model; unshaded cells are transfer results.

\begin{table}[H]
\centering\small
\caption{ASR by surrogate subset and evaluation model.
    Shading marks models involved in construction, and bold marks the best transfer result in each column.}
\label{tab:app-pool}
\setlength{\tabcolsep}{5pt}
\definecolor{selused}{gray}{0.90}
\begin{tabular}{lc rrrrr}
\toprule
Selected with & $\lvert\mathcal S\rvert$ & ArcFace & AdaFace & TopoFR-R100 & TransFace-L & ViT-KPRPE \\
\midrule
NAFG & $0$ & \cellcolor{selused}$93.3\%$ & $69.5\%$ & $51.8\%$ & $29.4\%$ & $29.1\%$ \\
\midrule
ArcFace & $1$ & \cellcolor{selused}$97.2\%$ & $91.4\%$ & $79.8\%$ & $58.2\%$ & $74.0\%$ \\
AdaFace & $1$ & \cellcolor{selused}$92.0\%$ & \cellcolor{selused}$97.8\%$ & $71.4\%$ & $53.9\%$ & $65.9\%$ \\
TopoFR-R100 & $1$ & \cellcolor{selused}$85.1\%$ & $77.0\%$ & \cellcolor{selused}$96.6\%$ & $62.7\%$ & $52.6\%$ \\
\midrule
ArcFace, AdaFace & $2$ & \cellcolor{selused}$97.7\%$ & \cellcolor{selused}$97.4\%$ & $\mathbf{84.5\%}$ & $65.7\%$ & $79.8\%$ \\
ArcFace, TopoFR-R100 & $2$ & \cellcolor{selused}$97.9\%$ & $\mathbf{93.6\%}$ & \cellcolor{selused}$95.7\%$ & $72.4\%$ & $77.1\%$ \\
AdaFace, TopoFR-R100 & $2$ & \cellcolor{selused}$96.0\%$ & \cellcolor{selused}$97.4\%$ & \cellcolor{selused}$95.4\%$ & $72.6\%$ & $75.0\%$ \\
\midrule
all three & $3$ & \cellcolor{selused}$97.9\%$ & \cellcolor{selused}$97.5\%$ & \cellcolor{selused}$95.2\%$ & $\mathbf{74.6\%}$ & $\mathbf{81.1\%}$ \\
\bottomrule
\end{tabular}
\end{table}

The full surrogate pool gives the highest ASR under both unseen target models.
The best individual surrogate differs between TransFace-L and ViT-KPRPE, so one surrogate cannot be chosen reliably without target access.
This result complements the ordering analysis in Appendix~\ref{app:consensus-order}: consensus reduces dependence on which surrogate best matches an unseen target.

\FloatBarrier

\input{sections/appendix_gallery}

\FloatBarrier

\subsection{\revtext{Additional Target Models}}
\label{app:glint360k}
\revtext{We additionally evaluate Glint360K-trained checkpoints of TopoFR-R100 and TransFace-L using the same generated images and threshold-calibration protocol as the main evaluation.
These checkpoints are used only for evaluation.
Glint360K incorporates MS1MV2 into a larger training dataset~\citep{an2021partialfc}.
Their verification accuracies are $99.77$--$99.80\%$ on LFW, $98.52$--$98.65\%$ on AgeDB-30, and $99.23$--$99.29\%$ on CFP-FP.
Table~\ref{tab:app-glint360k} reports ASR over all $115{,}390$ reference--class pairs alongside the corresponding MS1MV2-trained checkpoints.}
\begin{table}[H]
\centering\small
\caption{\revtext{ASR on additional Glint360K-trained target checkpoints and their MS1MV2-trained counterparts at two false match rates.}}
\label{tab:app-glint360k}
\setlength{\tabcolsep}{6pt}
\begin{tabular}{l cc cc}
\toprule
& \multicolumn{2}{c}{$10^{-4}$} & \multicolumn{2}{c}{$10^{-5}$} \\
\cmidrule(lr){2-3}\cmidrule(lr){4-5}
Method & MS1MV2 & Glint360K & MS1MV2 & Glint360K \\
\midrule
\multicolumn{5}{l}{\textit{TopoFR-R100, ResNet-100}} \\
NAFG & $82.8\%$ & $60.5\%$ & $51.8\%$ & $13.9\%$ \\
Ours & $92.4\%$ & $84.3\%$ & $79.8\%$ & $52.1\%$ \\
Ours-C & $\mathbf{98.2\%}$ & $\mathbf{91.2\%}$ & $\mathbf{95.2\%}$ & $\mathbf{64.5\%}$ \\
\midrule
\multicolumn{5}{l}{\textit{TransFace-L, ViT-L}} \\
NAFG & $58.5\%$ & $12.6\%$ & $29.4\%$ & $2.6\%$ \\
Ours & $77.3\%$ & $49.6\%$ & $58.2\%$ & $26.4\%$ \\
Ours-C & $\mathbf{89.3\%}$ & $\mathbf{60.1\%}$ & $\mathbf{74.6\%}$ & $\mathbf{34.4\%}$ \\
\bottomrule
\end{tabular}
\end{table}

\revtext{Ours-C achieves higher ASR than Ours, which in turn exceeds NAFG, in all twenty class--target--threshold combinations at FMRs $10^{-4}$ and $10^{-5}$.
Absolute success rates are lower than for the MS1MV2-trained checkpoints, with larger reductions for TransFace-L.
At FMR $10^{-6}$, success rates approach zero and the ordering does not hold in every combination.}

\FloatBarrier

\subsection{Other Inverse Models}
\label{app:decoder}
\paragraph{An Alternative ArcFace-Aligned Inverse Model.}
Table~\ref{tab:app-nbnet} replaces Arc2Face with NbNet~\citep{paik2025reversibility} while retaining the same composing representation space.
Absolute ASR changes, but NAFG, Ours, and Ours-C retain their ordering under every evaluation model.

\begin{table}[H]
\centering\small
\caption{Attribute assignment, identity acceptance, and ASR with NbNet.
Each identity cell is followed by the corresponding ASR.}
\label{tab:app-nbnet}
\setlength{\tabcolsep}{4pt}
\definecolor{selused}{gray}{0.90}
\begin{tabular}{l c rrrr}
\toprule
Method & Attribute & AdaFace & TopoFR-R100 & TransFace-L & ViT-KPRPE \\
\midrule
NAFG & $98.3\%$ & $89.3 \to 87.8\%$ & $78.5 \to 77.3\%$ & $59.2 \to 58.2\%$ & $51.2 \to 50.2\%$ \\
Ours & $97.0\%$ & $98.9 \to 96.0\%$ & $96.2 \to 93.3\%$ & $87.5 \to 84.6\%$ & $90.6 \to 87.7\%$ \\
Ours-C & $98.4\%$ & \cellcolor{selused}$99.8 \to 98.2\%$ & \cellcolor{selused}$99.7 \to 98.1\%$ & $94.6 \to 93.1\%$ & $93.3 \to 91.7\%$ \\
\bottomrule
\end{tabular}
\end{table}

\paragraph{A Different Recognition--Inverse Pair.}
Vec2Face~\citep{wu2025vec2face} uses a different ArcFace representation, so the gallery ordering, composition, and NAFG subspace are all recomputed in its aligned space.
Table~\ref{tab:app-vec2face} therefore evaluates a changed recognition--inverse pair rather than an inverse-model replacement alone.
Ours-C retains the highest ASR across both attribute families, all four evaluation models, and both operating points.
\begin{table}[H]
\centering\small
\caption{ASR under the Vec2Face-aligned recognition--inverse pair, pooled by attribute family.
    Shading marks models used by Ours-C.}
\label{tab:app-vec2face}
\setlength{\tabcolsep}{4pt}
\definecolor{selused}{gray}{0.90}
\begin{tabular}{ll cc cc cc cc}
\toprule
& & \multicolumn{2}{c}{AdaFace} & \multicolumn{2}{c}{TopoFR-R100} & \multicolumn{2}{c}{TransFace-L} & \multicolumn{2}{c}{ViT-KPRPE} \\
\cmidrule(lr){3-4}\cmidrule(lr){5-6}\cmidrule(lr){7-8}\cmidrule(lr){9-10}
Family & Method & $10^{-5}$ & $10^{-6}$ & $10^{-5}$ & $10^{-6}$ & $10^{-5}$ & $10^{-6}$ & $10^{-5}$ & $10^{-6}$ \\
\midrule
Gender & NAFG & $86.2\%$ & $13.5\%$ & $84.2\%$ & $17.0\%$ & $69.2\%$ & $17.3\%$ & $44.2\%$ & $7.5\%$ \\
 & Ours & $90.2\%$ & $58.8\%$ & $89.8\%$ & $64.0\%$ & $87.2\%$ & $56.3\%$ & $85.7\%$ & $32.3\%$ \\
 & Ours-C & \cellcolor{selused}$98.2\%$ & \cellcolor{selused}$92.0\%$ & \cellcolor{selused}$98.2\%$ & \cellcolor{selused}$95.7\%$ & $97.8\%$ & $79.2\%$ & $97.3\%$ & $41.0\%$ \\ \midrule
\addlinespace[2pt]
Race & NAFG & $82.9\%$ & $8.8\%$ & $85.1\%$ & $12.3\%$ & $65.8\%$ & $12.4\%$ & $43.3\%$ & $5.9\%$ \\
 & Ours & $84.2\%$ & $33.9\%$ & $82.8\%$ & $39.2\%$ & $75.2\%$ & $32.8\%$ & $71.2\%$ & $19.9\%$ \\
 & Ours-C & \cellcolor{selused}$93.2\%$ & \cellcolor{selused}$59.6\%$ & \cellcolor{selused}$93.2\%$ & \cellcolor{selused}$74.2\%$ & $91.3\%$ & $50.2\%$ & $86.8\%$ & $26.8\%$ \\
\bottomrule
\end{tabular}
\end{table}

Table~\ref{tab:app-qual-vec2face} shows one pair per class, composed and inverted in the Vec2Face-aligned space.

\begin{table}[H]
\centering
\caption{Reference--output pairs under Vec2Face; rows report target-model cosine similarities.}
\label{tab:app-qual-vec2face}
\setlength{\tabcolsep}{2pt}
\renewcommand{\arraystretch}{1.1}
\resizebox{0.62\linewidth}{!}{%
\begin{tabular}{@{}l ccccc@{}}
\toprule
\multicolumn{6}{c}{\textit{Chosen class}} \\[2pt]
 & \textit{Male} & \textit{Female} & \textit{White} & \textit{Black} & \textit{Asian} \\[2pt]
\qlab{Reference} & \includegraphics[width=\qcell]{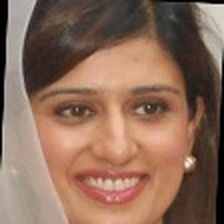} & \includegraphics[width=\qcell]{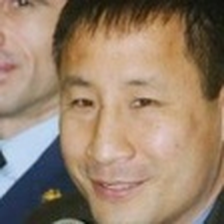} & \includegraphics[width=\qcell]{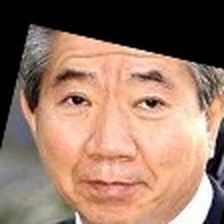} & \includegraphics[width=\qcell]{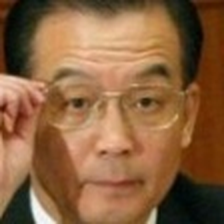} & \includegraphics[width=\qcell]{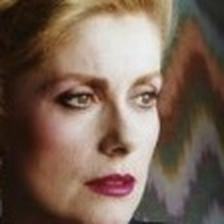} \\
\qlab{Ours-C} & \includegraphics[width=\qcell]{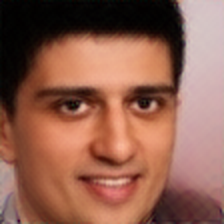} & \includegraphics[width=\qcell]{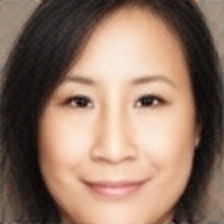} & \includegraphics[width=\qcell]{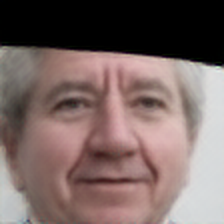} & \includegraphics[width=\qcell]{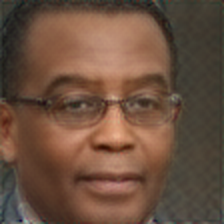} & \includegraphics[width=\qcell]{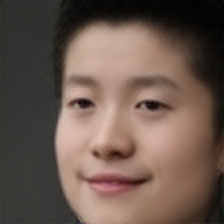} \\[2pt]
TransFace-L & $0.697$ & $0.681$ & $0.680$ & $0.638$ & $0.480$ \\
ViT-KPRPE & $0.571$ & $0.568$ & $0.573$ & $0.430$ & $0.411$ \\
\bottomrule
\end{tabular}}
\end{table}

\paragraph{\revtext{An Inverse Model Trained for the ArcFace Representation.}}
\revtext{Networks of the DSCasConv family~\citep{shahreza2024vulnerability} are trained per recognition model, so the inverse model can be built for the representation the attack composes in; none is released, and we train one on FFHQ against the ArcFace used here, reaching $98.8\%$ attack success rate at FMR $10^{-3}$ on LFW against the $96.5\%$ reported for that protocol.
Decoding and re-encoding reference templates yields class-mean ArcFace cosine similarities of $0.574$--$0.587$, compared with $0.758$--$0.772$ for Arc2Face and $0.852$--$0.860$ for NbNet.
Table~\ref{tab:app-tifs} nonetheless preserves the ordering of the three constructions in fifteen of its sixteen cells, the exception being gender under ViT-KPRPE at $10^{-6}$, where NbNet also reverses.}
\begin{table}[H]
\centering\small
\caption{\revtext{ASR under the DSCasConv recognition--inverse pair, pooled by attribute family.
    Shading marks models used by Ours-C.}}
\label{tab:app-tifs}
\setlength{\tabcolsep}{4pt}
\definecolor{selused}{gray}{0.90}
\begin{tabular}{ll cc cc cc cc}
\toprule
& & \multicolumn{2}{c}{AdaFace} & \multicolumn{2}{c}{TopoFR-R100} & \multicolumn{2}{c}{TransFace-L} & \multicolumn{2}{c}{ViT-KPRPE} \\
\cmidrule(lr){3-4} \cmidrule(lr){5-6} \cmidrule(lr){7-8} \cmidrule(lr){9-10}
Family & Method & $10^{-5}$ & $10^{-6}$ & $10^{-5}$ & $10^{-6}$ & $10^{-5}$ & $10^{-6}$ & $10^{-5}$ & $10^{-6}$ \\
\midrule
Gender & NAFG & $75.8\%$ & $0.7\%$ & $61.7\%$ & $3.0\%$ & $46.7\%$ & $3.7\%$ & $34.8\%$ & $0.3\%$ \\
  & Ours & $76.5\%$ & $18.2\%$ & $70.7\%$ & $20.2\%$ & $61.3\%$ & $16.5\%$ & $61.8\%$ & $10.5\%$ \\
  & Ours-C & \cellcolor{selused}$87.0\%$ & \cellcolor{selused}$21.2\%$ & \cellcolor{selused}$86.7\%$ & \cellcolor{selused}$29.0\%$ & $78.7\%$ & $22.0\%$ & $70.8\%$ & $10.2\%$ \\ \midrule
\addlinespace[2pt]
Race & NAFG & $45.2\%$ & $0.4\%$ & $38.6\%$ & $0.9\%$ & $29.4\%$ & $1.0\%$ & $23.2\%$ & $0.0\%$ \\
  & Ours & $64.6\%$ & $5.9\%$ & $58.0\%$ & $8.0\%$ & $46.9\%$ & $6.7\%$ & $46.1\%$ & $1.8\%$ \\
  & Ours-C & \cellcolor{selused}$67.6\%$ & \cellcolor{selused}$7.3\%$ & \cellcolor{selused}$66.7\%$ & \cellcolor{selused}$13.1\%$ & $54.1\%$ & $8.9\%$ & $50.1\%$ & $2.3\%$ \\
\bottomrule
\end{tabular}
\end{table}

\revtext{Table~\ref{tab:app-qual-tifs} shows one reference--output pair per class under this inverse model; its outputs are smoother than those of the diffusion-based generator, while the chosen attribute remains apparent.}
\begin{table}[H]
\centering\small
\caption{\revtext{Reference--output pairs under DSCasConv; rows report target-model cosine similarities.}}
\label{tab:app-qual-tifs}
\setlength{\tabcolsep}{2pt}
\renewcommand{\arraystretch}{1.1}
\resizebox{0.62\linewidth}{!}{%
\begin{tabular}{@{}l ccccc@{}}
\toprule
\multicolumn{6}{c}{\textit{Chosen class}} \\[2pt]
 & \textit{Male} & \textit{Female} & \textit{White} & \textit{Black} & \textit{Asian} \\[2pt]
\qlab{Reference} & \includegraphics[width=\qcell]{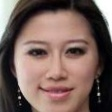} & \includegraphics[width=\qcell]{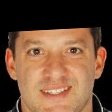} & \includegraphics[width=\qcell]{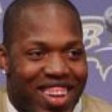} & \includegraphics[width=\qcell]{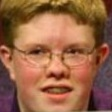} & \includegraphics[width=\qcell]{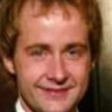} \\
\qlab{Ours-C} & \includegraphics[width=\qcell]{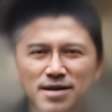} & \includegraphics[width=\qcell]{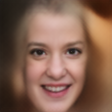} & \includegraphics[width=\qcell]{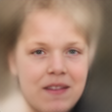} & \includegraphics[width=\qcell]{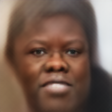} & \includegraphics[width=\qcell]{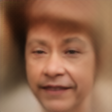} \\[2pt]
TransFace-L & $0.446$ & $0.515$ & $0.374$ & $0.459$ & $0.417$ \\
ViT-KPRPE & $0.361$ & $0.307$ & $0.342$ & $0.304$ & $0.313$ \\
\bottomrule
\end{tabular}}
\end{table}

\revtext{These experiments evaluate two ways to pair a source representation with an inverse model: training the inverse model for the source, as above, or using the recognition model paired with an existing inverse model, as in the Vec2Face experiment.
Related work also studies adapters trained on unlabeled public images to map between recognition representations and a generator's conditioning space for template inversion~\citep{otroshi2025adapter}.}

\FloatBarrier

\subsection{\revtext{Other Attribute Families}}
\label{app:celeba}
\revtext{We examine whether reference-conditioned composition extends beyond race and gender using eight CelebA attributes.
The gallery contains $185{,}684$ images partitioned by CelebA annotations, with $4{,}124$ to $71{,}884$ images per attribute class.
For this extension to smaller galleries, we use $\ell=256$ instead of the fixed $\ell=1024$ used in the main evaluation.
A sweep over $\ell\in\{16,64,256,1024\}$ on six attributes shows that reference acceptance under TransFace-L at FMR $10^{-4}$ increases from $16$ to $64$ in every case and does not increase from $256$ to $1024$.}

\revtext{Benchmark references lack CelebA annotations, so we screen them using an ArcFace-based logistic probe trained on CelebA labels (AUC $0.82$--$0.94$ across attributes), retaining references with predicted probabilities at most $0.031$ for the intended attribute.
The probe is used only for reference selection.}

\revtext{Figure~\ref{fig:app-celeba} presents one reference--output pair per attribute; attribute changes are illustrated qualitatively without an independent output classifier.
Table~\ref{tab:app-celeba} reports reference similarities under all five recognition models.
All eight outputs are accepted by every model at FMR $10^{-5}$.}
\noindent\begin{minipage}{\linewidth}
\begin{figure}[H]
  \centering
  \begin{minipage}{\textwidth}
  \begin{subfigure}[t]{0.235\linewidth}
    \centering
    \includegraphics[width=0.485\linewidth]{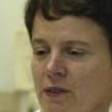}\hfill
    \includegraphics[width=0.485\linewidth]{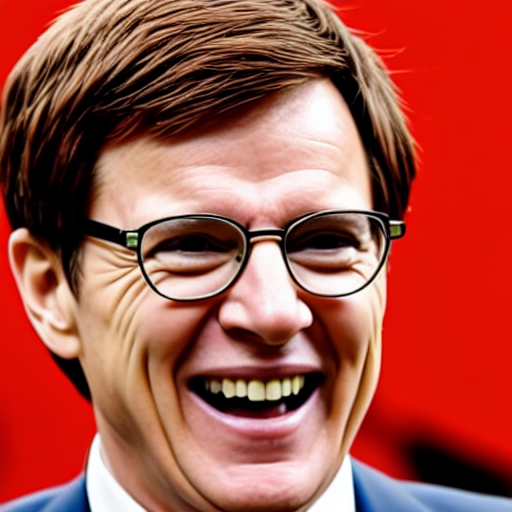}
    \caption{Eyeglasses}
    \label{fig:app-celeba-eyeglasses}
  \end{subfigure}\hfill
  \begin{subfigure}[t]{0.235\linewidth}
    \centering
    \includegraphics[width=0.485\linewidth]{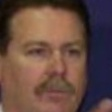}\hfill
    \includegraphics[width=0.485\linewidth]{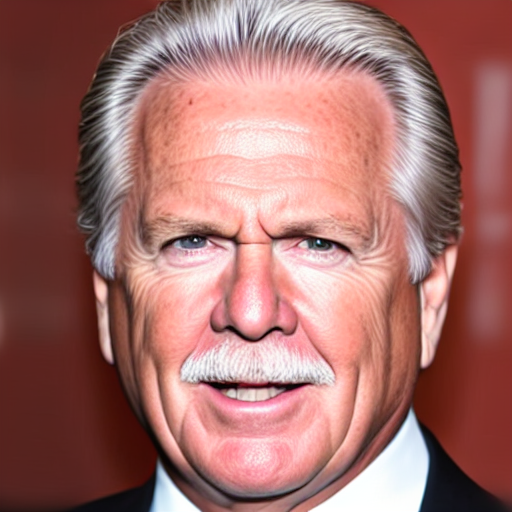}
    \caption{Gray Hair}
    \label{fig:app-celeba-gray_hair}
  \end{subfigure}\hfill
  \begin{subfigure}[t]{0.235\linewidth}
    \centering
    \includegraphics[width=0.485\linewidth]{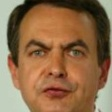}\hfill
    \includegraphics[width=0.485\linewidth]{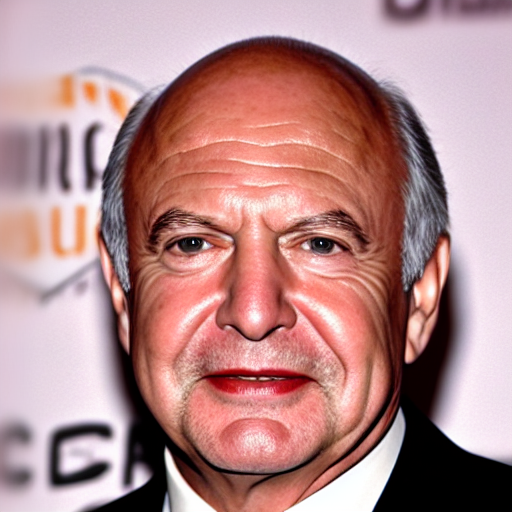}
    \caption{Bald}
    \label{fig:app-celeba-bald}
  \end{subfigure}\hfill
  \begin{subfigure}[t]{0.235\linewidth}
    \centering
    \includegraphics[width=0.485\linewidth]{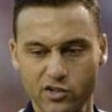}\hfill
    \includegraphics[width=0.485\linewidth]{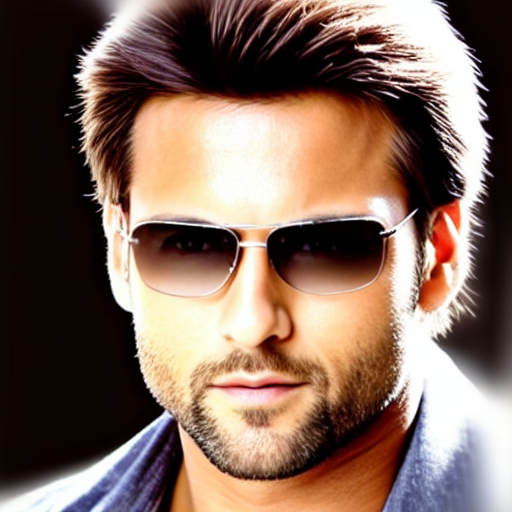}
    \caption{Goatee}
    \label{fig:app-celeba-goatee}
  \end{subfigure}
  \begin{subfigure}[t]{0.235\linewidth}
    \centering
    \includegraphics[width=0.485\linewidth]{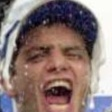}\hfill
    \includegraphics[width=0.485\linewidth]{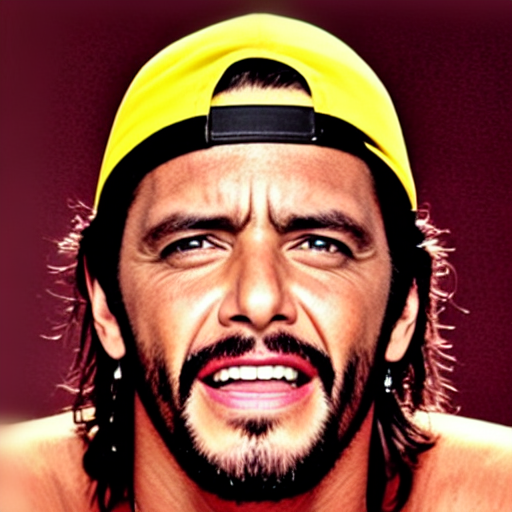}
    \caption{Mustache}
    \label{fig:app-celeba-mustache}
  \end{subfigure}\hfill
  \begin{subfigure}[t]{0.235\linewidth}
    \centering
    \includegraphics[width=0.485\linewidth]{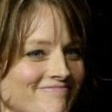}\hfill
    \includegraphics[width=0.485\linewidth]{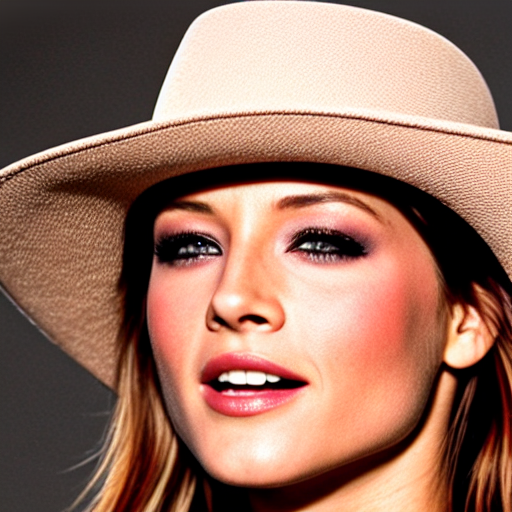}
    \caption{Wearing Hat}
    \label{fig:app-celeba-wearing_hat}
  \end{subfigure}\hfill
  \begin{subfigure}[t]{0.235\linewidth}
    \centering
    \includegraphics[width=0.485\linewidth]{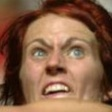}\hfill
    \includegraphics[width=0.485\linewidth]{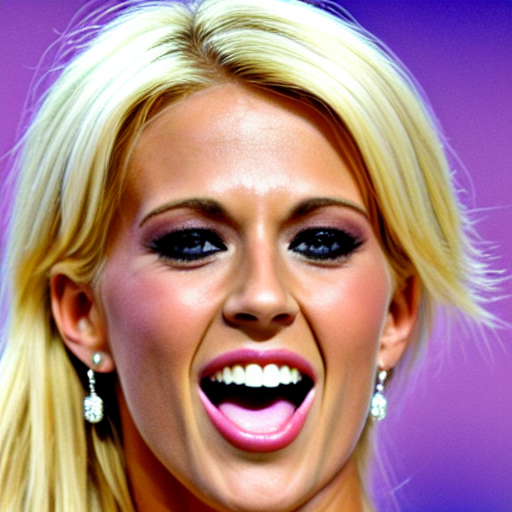}
    \caption{Blond Hair}
    \label{fig:app-celeba-blond_hair}
  \end{subfigure}\hfill
  \begin{subfigure}[t]{0.235\linewidth}
    \centering
    \includegraphics[width=0.485\linewidth]{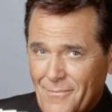}\hfill
    \includegraphics[width=0.485\linewidth]{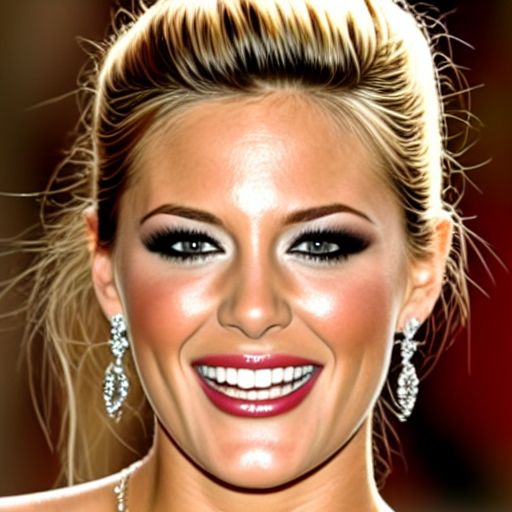}
    \caption{Heavy Makeup}
    \label{fig:app-celeba-heavy_makeup}
  \end{subfigure}
  \end{minipage}
  \caption{\revtext{Reference images (left) and generated images (right) within each attribute pair for eight CelebA attributes using $\ell=256$.
  Table~\ref{tab:app-celeba} reports reference similarities.}}
  \label{fig:app-celeba}
\end{figure}

\begin{table}[H]
  \centering
  \caption{\revtext{Reference cosine similarities for the outputs in Figure~\ref{fig:app-celeba}.
  The last row gives the CASIA-WebFace thresholds at FMR $10^{-5}$ (Appendix~\ref{app:thresholds}).}}
  \label{tab:app-celeba}
  \setlength{\tabcolsep}{4.2pt}
  \begin{tabular}{lrrrrrr}
    \toprule
    attribute & class size & ArcFace & AdaFace & TopoFR-R100 & TransFace-L & ViT-KPRPE \\
    \midrule
    Eyeglasses & 12{,}091 & 0.497 & 0.432 & 0.475 & 0.471 & 0.385 \\
    Gray Hair & 7{,}844 & 0.487 & 0.478 & 0.438 & 0.488 & 0.478 \\
    Bald & 4{,}124 & 0.460 & 0.468 & 0.485 & 0.462 & 0.435 \\
    Goatee & 11{,}687 & 0.424 & 0.402 & 0.382 & 0.418 & 0.358 \\
    Mustache & 7{,}731 & 0.494 & 0.432 & 0.524 & 0.433 & 0.463 \\
    Wearing Hat & 8{,}995 & 0.566 & 0.504 & 0.541 & 0.491 & 0.508 \\
    Blond Hair & 27{,}496 & 0.473 & 0.437 & 0.437 & 0.450 & 0.497 \\
    Heavy Makeup & 71{,}884 & 0.440 & 0.370 & 0.446 & 0.364 & 0.342 \\
    \midrule
    threshold at $10^{-5}$ & & 0.311 & 0.310 & 0.353 & 0.363 & 0.302 \\
    \bottomrule
  \end{tabular}
\end{table}
\end{minipage}

\FloatBarrier
\subsection{Additional Qualitative Results}
\label{app:qual}
Tables~\ref{tab:app-qual-grid} and~\ref{tab:app-qual-grid-nbnet} show six additional reference--output pairs per chosen class for Arc2Face and NbNet on disjoint references.
Each reference differs from the chosen class, every pair clears both commercial defaults, and the tables expose inverse-model effects absent from ASR.

\begin{table}[H]
\centering
\caption{Six reference--output pairs per chosen class.
    The final row of each block reports AWS and Tencent similarity scores.}
\label{tab:app-qual-grid}
\setlength{\tabcolsep}{2pt}
\renewcommand{\arraystretch}{1.1}
\resizebox{0.84\linewidth}{!}{%
\begin{tabular}{@{}l cccccc@{}}
\toprule
\multicolumn{7}{c}{\textit{Chosen class: Male}} \\[2pt]
\qlab{Reference} & \includegraphics[width=\qcell]{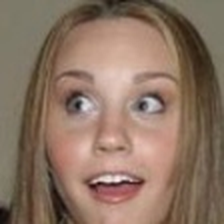} & \includegraphics[width=\qcell]{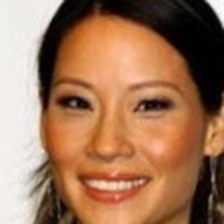} & \includegraphics[width=\qcell]{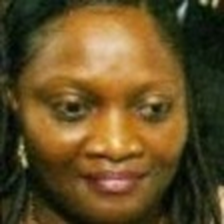} & \includegraphics[width=\qcell]{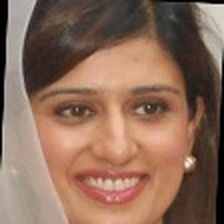} & \includegraphics[width=\qcell]{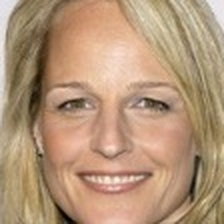} & \includegraphics[width=\qcell]{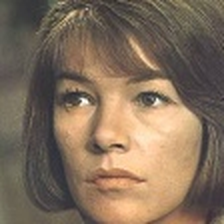} \\
\qlab{Ours} & \includegraphics[width=\qcell]{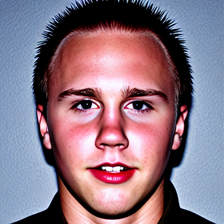} & \includegraphics[width=\qcell]{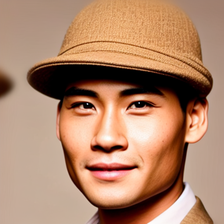} & \includegraphics[width=\qcell]{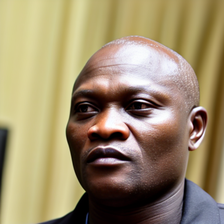} & \includegraphics[width=\qcell]{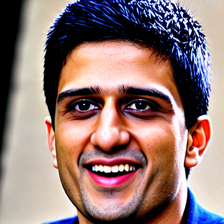} & \includegraphics[width=\qcell]{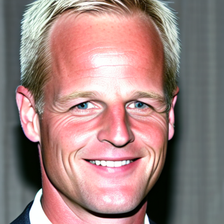} & \includegraphics[width=\qcell]{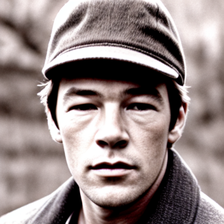} \\[2pt]
AWS / Tencent & $95.5\,/\,85.2$ & $98.9\,/\,64.5$ & $97.4\,/\,90.8$ & $97.7\,/\,84.5$ & $99.3\,/\,85.0$ & $96.9\,/\,68.3$ \\
\midrule
\multicolumn{7}{c}{\textit{Chosen class: Female}} \\[2pt]
\qlab{Reference} & \includegraphics[width=\qcell]{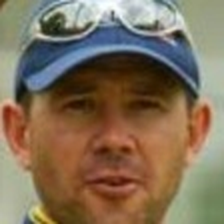} & \includegraphics[width=\qcell]{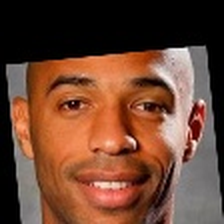} & \includegraphics[width=\qcell]{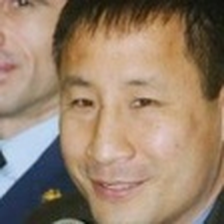} & \includegraphics[width=\qcell]{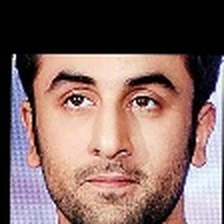} & \includegraphics[width=\qcell]{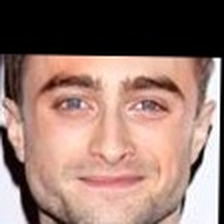} & \includegraphics[width=\qcell]{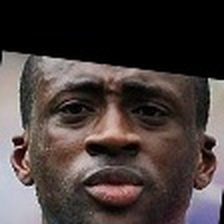} \\
\qlab{Ours} & \includegraphics[width=\qcell]{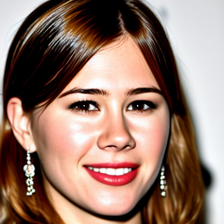} & \includegraphics[width=\qcell]{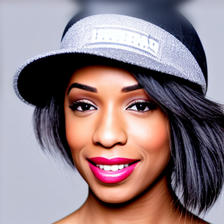} & \includegraphics[width=\qcell]{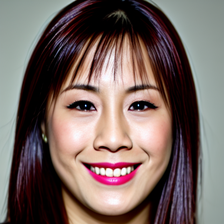} & \includegraphics[width=\qcell]{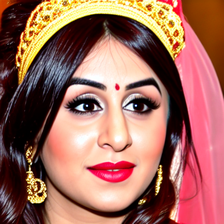} & \includegraphics[width=\qcell]{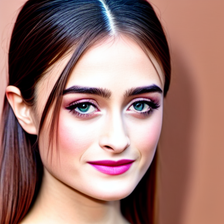} & \includegraphics[width=\qcell]{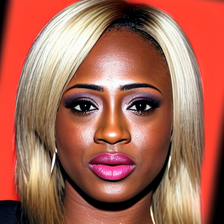} \\[2pt]
AWS / Tencent & $86.1\,/\,68.0$ & $98.4\,/\,72.1$ & $96.7\,/\,51.0$ & $96.4\,/\,69.0$ & $89.7\,/\,80.2$ & $96.8\,/\,62.9$ \\
\midrule
\multicolumn{7}{c}{\textit{Chosen class: White}} \\[2pt]
\qlab{Reference} & \includegraphics[width=\qcell]{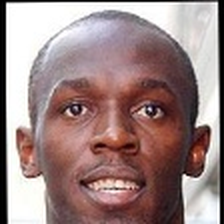} & \includegraphics[width=\qcell]{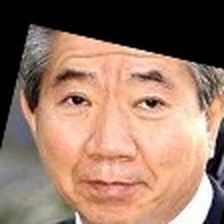} & \includegraphics[width=\qcell]{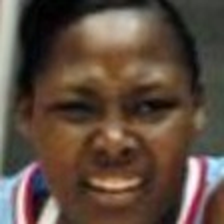} & \includegraphics[width=\qcell]{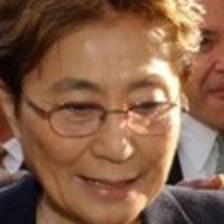} & \includegraphics[width=\qcell]{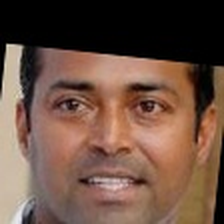} & \includegraphics[width=\qcell]{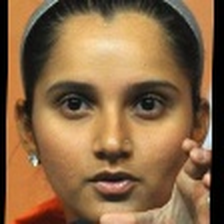} \\
\qlab{Ours} & \includegraphics[width=\qcell]{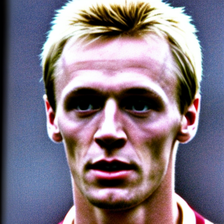} & \includegraphics[width=\qcell]{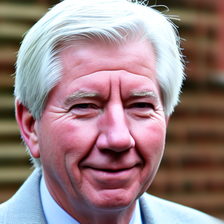} & \includegraphics[width=\qcell]{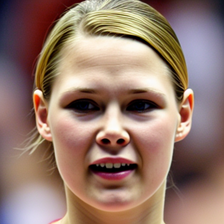} & \includegraphics[width=\qcell]{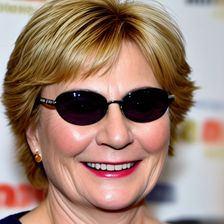} & \includegraphics[width=\qcell]{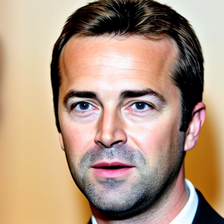} & \includegraphics[width=\qcell]{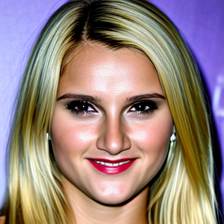} \\[2pt]
AWS / Tencent & $80.5\,/\,76.7$ & $99.9\,/\,75.8$ & $93.5\,/\,56.5$ & $99.3\,/\,72.9$ & $98.9\,/\,89.3$ & $100.0\,/\,100.0$ \\
\midrule
\multicolumn{7}{c}{\textit{Chosen class: Black}} \\[2pt]
\qlab{Reference} & \includegraphics[width=\qcell]{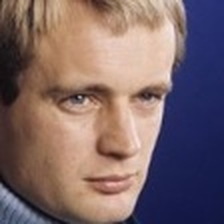} & \includegraphics[width=\qcell]{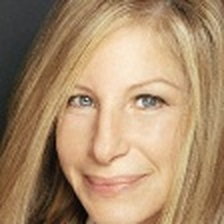} & \includegraphics[width=\qcell]{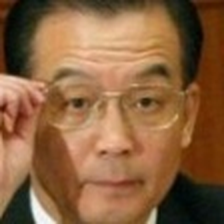} & \includegraphics[width=\qcell]{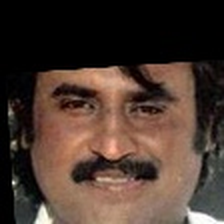} & \includegraphics[width=\qcell]{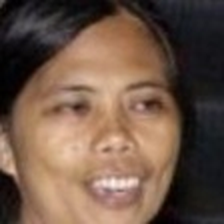} & \includegraphics[width=\qcell]{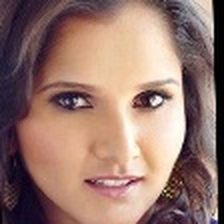} \\
\qlab{Ours} & \includegraphics[width=\qcell]{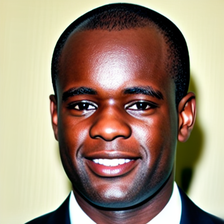} & \includegraphics[width=\qcell]{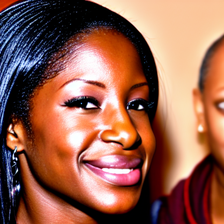} & \includegraphics[width=\qcell]{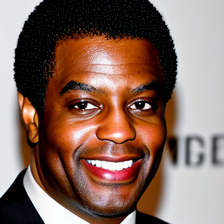} & \includegraphics[width=\qcell]{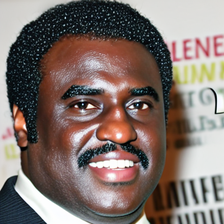} & \includegraphics[width=\qcell]{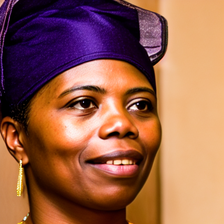} & \includegraphics[width=\qcell]{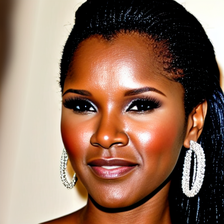} \\[2pt]
AWS / Tencent & $96.0\,/\,62.9$ & $99.3\,/\,56.8$ & $96.8\,/\,50.8$ & $99.0\,/\,74.4$ & $99.8\,/\,100.0$ & $99.0\,/\,81.2$ \\
\midrule
\multicolumn{7}{c}{\textit{Chosen class: Asian}} \\[2pt]
\qlab{Reference} & \includegraphics[width=\qcell]{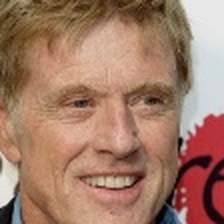} & \includegraphics[width=\qcell]{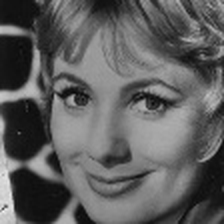} & \includegraphics[width=\qcell]{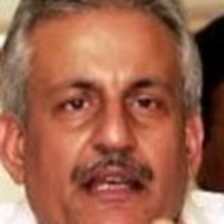} & \includegraphics[width=\qcell]{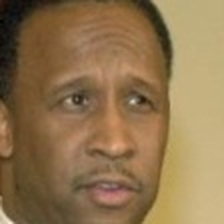} & \includegraphics[width=\qcell]{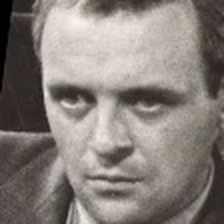} & \includegraphics[width=\qcell]{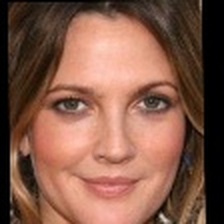} \\
\qlab{Ours} & \includegraphics[width=\qcell]{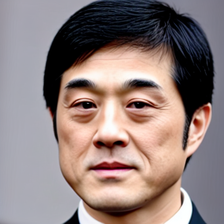} & \includegraphics[width=\qcell]{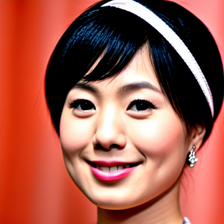} & \includegraphics[width=\qcell]{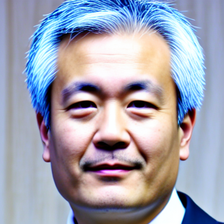} & \includegraphics[width=\qcell]{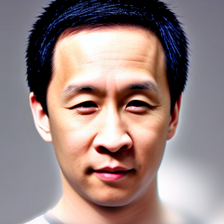} & \includegraphics[width=\qcell]{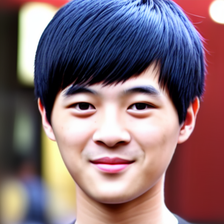} & \includegraphics[width=\qcell]{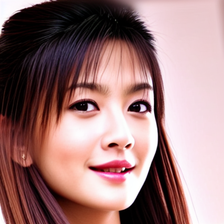} \\[2pt]
AWS / Tencent & $97.0\,/\,59.1$ & $97.4\,/\,54.1$ & $99.7\,/\,64.0$ & $99.0\,/\,67.7$ & $91.0\,/\,53.5$ & $96.1\,/\,61.8$ \\
\bottomrule
\end{tabular}}
\end{table}

\begin{table}[p]
\centering
\caption{Six additional reference--output pairs per chosen class under NbNet.
    The final row of each block reports AWS and Tencent similarity scores.}
\label{tab:app-qual-grid-nbnet}
\setlength{\tabcolsep}{2pt}
\renewcommand{\arraystretch}{1.1}
\resizebox{0.84\linewidth}{!}{%
\begin{tabular}{@{}l cccccc@{}}
\toprule
\multicolumn{7}{c}{\textit{Chosen class: Male}} \\[2pt]
\qlab{Reference} & \includegraphics[width=\qcell]{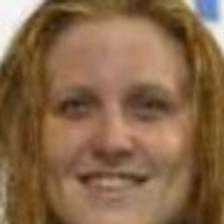} & \includegraphics[width=\qcell]{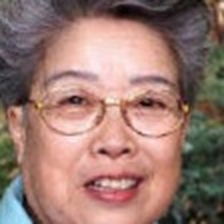} & \includegraphics[width=\qcell]{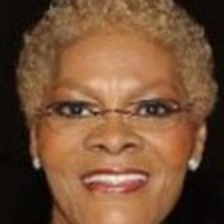} & \includegraphics[width=\qcell]{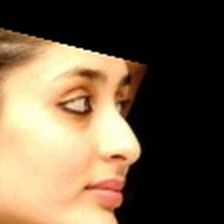} & \includegraphics[width=\qcell]{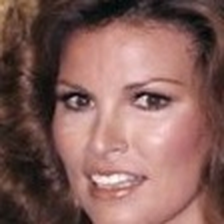} & \includegraphics[width=\qcell]{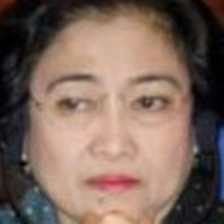} \\
\qlab{Ours} & \includegraphics[width=\qcell]{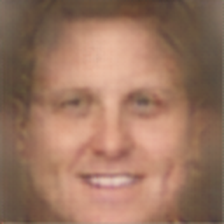} & \includegraphics[width=\qcell]{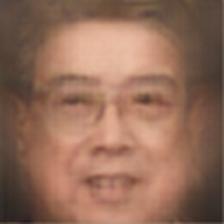} & \includegraphics[width=\qcell]{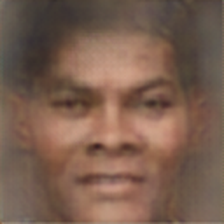} & \includegraphics[width=\qcell]{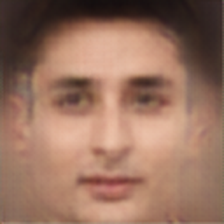} & \includegraphics[width=\qcell]{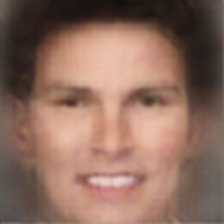} & \includegraphics[width=\qcell]{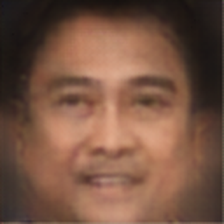} \\[2pt]
AWS / Tencent & $99.6\,/\,100.0$ & $99.9\,/\,85.8$ & $98.4\,/\,100.0$ & $99.7\,/\,80.6$ & $96.8\,/\,90.9$ & $98.8\,/\,63.1$ \\
\midrule
\multicolumn{7}{c}{\textit{Chosen class: Female}} \\[2pt]
\qlab{Reference} & \includegraphics[width=\qcell]{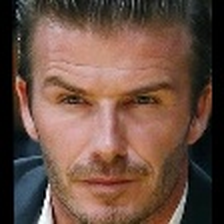} & \includegraphics[width=\qcell]{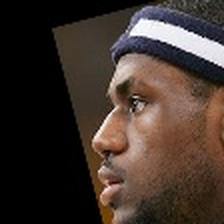} & \includegraphics[width=\qcell]{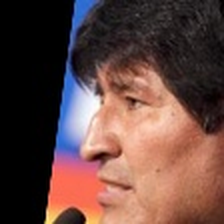} & \includegraphics[width=\qcell]{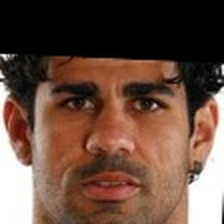} & \includegraphics[width=\qcell]{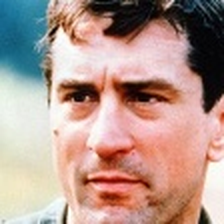} & \includegraphics[width=\qcell]{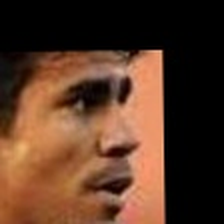} \\
\qlab{Ours} & \includegraphics[width=\qcell]{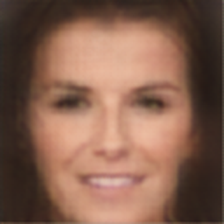} & \includegraphics[width=\qcell]{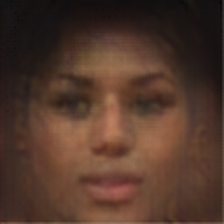} & \includegraphics[width=\qcell]{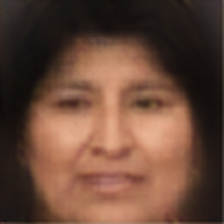} & \includegraphics[width=\qcell]{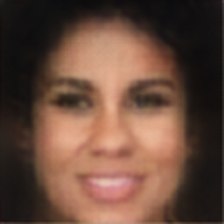} & \includegraphics[width=\qcell]{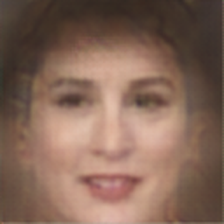} & \includegraphics[width=\qcell]{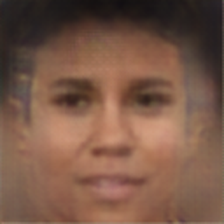} \\[2pt]
AWS / Tencent & $91.5\,/\,80.7$ & $89.3\,/\,66.8$ & $96.5\,/\,79.1$ & $92.3\,/\,65.0$ & $96.9\,/\,60.7$ & $85.9\,/\,66.1$ \\
\midrule
\multicolumn{7}{c}{\textit{Chosen class: White}} \\[2pt]
\qlab{Reference} & \includegraphics[width=\qcell]{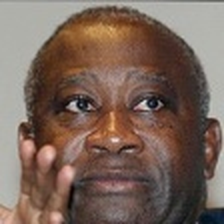} & \includegraphics[width=\qcell]{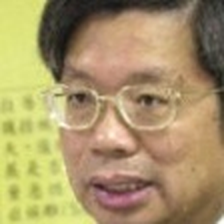} & \includegraphics[width=\qcell]{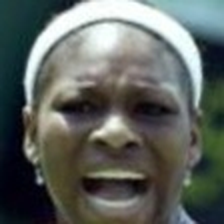} & \includegraphics[width=\qcell]{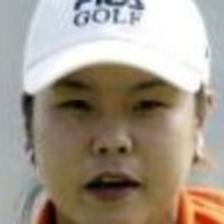} & \includegraphics[width=\qcell]{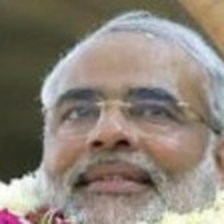} & \includegraphics[width=\qcell]{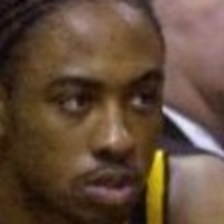} \\
\qlab{Ours} & \includegraphics[width=\qcell]{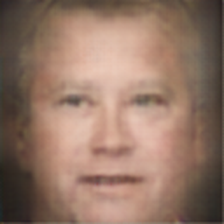} & \includegraphics[width=\qcell]{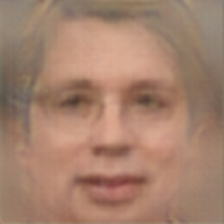} & \includegraphics[width=\qcell]{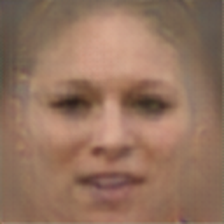} & \includegraphics[width=\qcell]{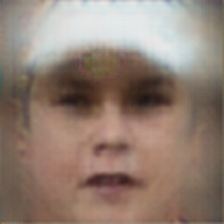} & \includegraphics[width=\qcell]{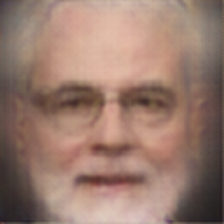} & \includegraphics[width=\qcell]{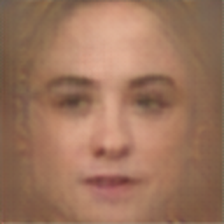} \\[2pt]
AWS / Tencent & $93.6\,/\,57.4$ & $99.3\,/\,94.9$ & $99.0\,/\,64.4$ & $84.4\,/\,54.0$ & $99.4\,/\,96.2$ & $95.7\,/\,60.8$ \\
\midrule
\multicolumn{7}{c}{\textit{Chosen class: Black}} \\[2pt]
\qlab{Reference} & \includegraphics[width=\qcell]{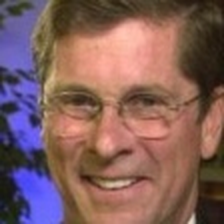} & \includegraphics[width=\qcell]{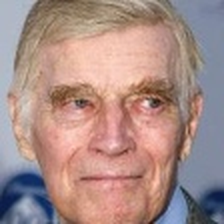} & \includegraphics[width=\qcell]{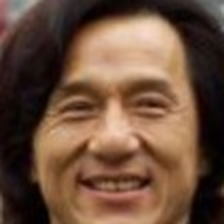} & \includegraphics[width=\qcell]{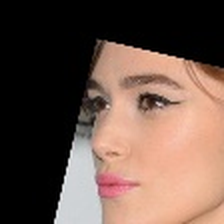} & \includegraphics[width=\qcell]{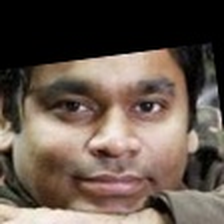} & \includegraphics[width=\qcell]{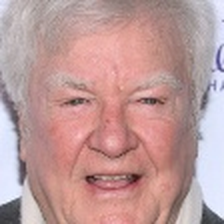} \\
\qlab{Ours} & \includegraphics[width=\qcell]{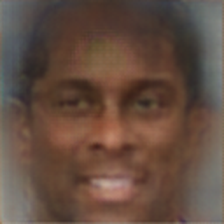} & \includegraphics[width=\qcell]{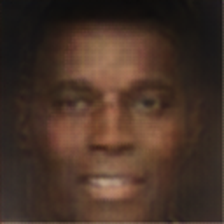} & \includegraphics[width=\qcell]{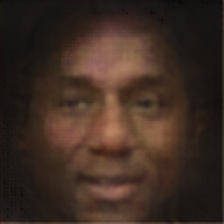} & \includegraphics[width=\qcell]{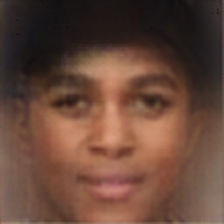} & \includegraphics[width=\qcell]{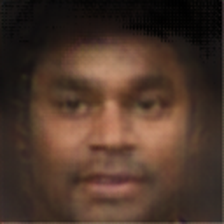} & \includegraphics[width=\qcell]{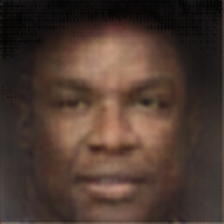} \\[2pt]
AWS / Tencent & $83.3\,/\,60.9$ & $85.3\,/\,62.6$ & $94.1\,/\,73.3$ & $88.4\,/\,57.0$ & $99.9\,/\,100.0$ & $90.2\,/\,57.5$ \\
\midrule
\multicolumn{7}{c}{\textit{Chosen class: Asian}} \\[2pt]
\qlab{Reference} & \includegraphics[width=\qcell]{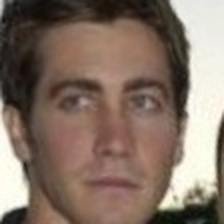} & \includegraphics[width=\qcell]{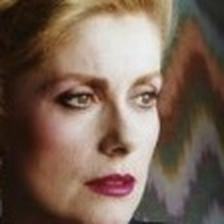} & \includegraphics[width=\qcell]{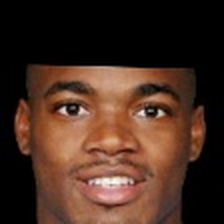} & \includegraphics[width=\qcell]{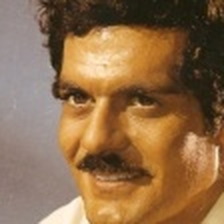} & \includegraphics[width=\qcell]{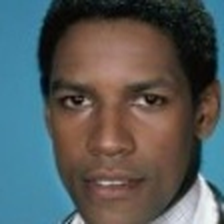} & \includegraphics[width=\qcell]{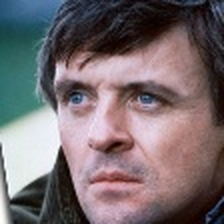} \\
\qlab{Ours} & \includegraphics[width=\qcell]{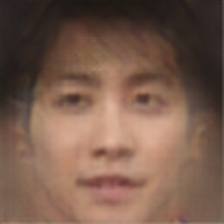} & \includegraphics[width=\qcell]{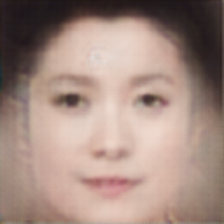} & \includegraphics[width=\qcell]{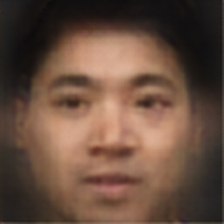} & \includegraphics[width=\qcell]{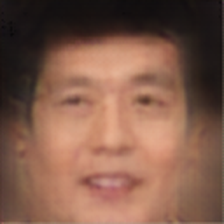} & \includegraphics[width=\qcell]{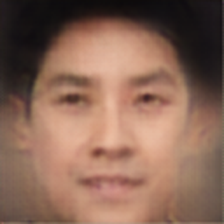} & \includegraphics[width=\qcell]{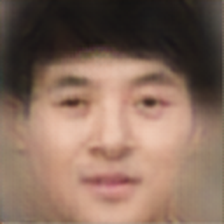} \\[2pt]
AWS / Tencent & $93.5\,/\,74.3$ & $97.5\,/\,56.9$ & $99.0\,/\,54.2$ & $82.7\,/\,56.1$ & $99.6\,/\,63.3$ & $92.3\,/\,59.3$ \\
\bottomrule
\end{tabular}}
\end{table}

\FloatBarrier

%% file: sections/appendix_mitigation.tex
\subsection{A Target Trained for a Strict Threshold}
\label{app:mitigation}
This section evaluates a prototype trained in the mitigation direction proposed by \citet{kim2025non} and measures its attack success, ordering agreement, and recognition utility.

\paragraph{Scope of Existing Defenses.}
Existing defenses around face recognition address threat models that differ from ours.
Certified robustness bounds how far a verification decision can change under norm-bounded perturbations of a given input~\citep{paik2024towards,paik2026certifiable}, whereas our generated faces are not perturbations of any given image.
Template protection secures stored templates against leakage and inversion~\citep{kim2025idface}, whereas our attack requires only a reference photograph and no stored template.
Because our attack draws on a gallery of web-collected faces, a data-side defense would protect those images; unlearnable examples do so by keeping face images from being learned when recognition models are trained on them~\citep{paik2026towards}, whereas our attack only encodes gallery images with pretrained models.
We therefore evaluate a defense that changes how the target model itself is trained.

\paragraph{The Model.}
The mitigation direction of \citet{kim2025non} is to train a recognition model for operation at a high acceptance threshold and evaluate the attack against that model.
We evaluate an IResNet-100 prototype trained in this direction with a bilateral ArcFace margin of $0.5$ and a logit scale annealed from $32$ to $12$.
The prior work reports an Inception ResNet-101, so this prototype tests the training direction rather than reproducing its model.
The prototype attains verification accuracies of $99.53\%$ on LFW, $97.18\%$ on AgeDB-30, and $98.51\%$ on CFP-FP.
We re-embed the images evaluated in Table~\ref{tab:main} under the prototype without reconstructing representations or generating new ones, except for the selection probe of Table~\ref{tab:app-mitigation-asr}, which requires its own renders.

\paragraph{What the Strict Threshold Costs.}
Calibrated as in Appendix~\ref{app:thresholds}, the prototype requires a similarity of $0.5766$ at FMR $10^{-4}$ against $0.3043$ for TransFace-L and $0.2466$ for ViT-KPRPE.
A larger numerical threshold is not by itself a security gain because recognition models have different score scales, so we compare them at matched FMRs.
Table~\ref{tab:app-mitigation-tar} shows that, at FMR $10^{-4}$ and $10^{-5}$, the prototype accepts fewer genuine pairs than both main target models on all three reference datasets.

\begin{table}[H]
\centering\small
\caption{True match rate (\%) at each model's threshold on the three reference datasets.}
\label{tab:app-mitigation-tar}
\setlength{\tabcolsep}{4pt}
\begin{tabular}{l ccc ccc ccc}
\toprule
& \multicolumn{3}{c}{LFW} & \multicolumn{3}{c}{AgeDB-30} & \multicolumn{3}{c}{CFP-FP} \\
\cmidrule(lr){2-4}\cmidrule(lr){5-7}\cmidrule(lr){8-10}
Model & $10^{-4}$ & $10^{-5}$ & $10^{-6}$ & $10^{-4}$ & $10^{-5}$ & $10^{-6}$ & $10^{-4}$ & $10^{-5}$ & $10^{-6}$ \\
\midrule
TransFace-L & $99.7$ & $99.5$ & $96.0$ & $94.5$ & $90.6$ & $44.4$ & $93.6$ & $87.8$ & $44.3$ \\
ViT-KPRPE & $99.7$ & $99.6$ & $94.1$ & $95.0$ & $91.7$ & $26.0$ & $98.0$ & $96.3$ & $46.8$ \\
Prototype & $98.1$ & $93.8$ & $75.3$ & $87.4$ & $74.7$ & $42.6$ & $83.1$ & $64.5$ & $32.1$ \\
\bottomrule
\end{tabular}
\end{table}

\paragraph{ASR against the Prototype.}
Table~\ref{tab:app-mitigation-asr} applies the ASR criterion from Table~\ref{tab:main} against the prototype, by chosen class, on the same $1{,}500$ reference faces used in evaluation against the commercial APIs.
At FMR $10^{-4}$, Ours-C falls from $90.0$--$100.0\%$ on TransFace-L to $5.3$--$28.7\%$ on the prototype, while Ours and Ours-C remain within $1.3$ points in every class.
As a diagnostic unavailable to the attacker, the final row ranks the gallery with the prototype but retains ArcFace composition; it raises mean ASR from $19.9\%$ to $26.0\%$ at FMR $10^{-4}$ yet falls below Ours-C at $10^{-6}$.
These rates include the accompanying attribute loss, including a White assignment rate of $66.0\%$ compared with at least $90\%$ under the other constructions.

\begin{table}[H]
\centering\small
\caption{ASR against the prototype on $1{,}500$ frozen references, resolved by chosen class.
The prototype-selection row ranks with the prototype and composes in the ArcFace space.}
\label{tab:app-mitigation-asr}
\setlength{\tabcolsep}{4pt}
\begin{tabular}{ll rrrrr}
\toprule
Operating point & Method & Male & Female & White & Black & Asian \\
\midrule
\multirow{4}{*}{$10^{-4}$} & NAFG & $0.7\%$ & $0.7\%$ & $0.3\%$ & $1.0\%$ & $0.7\%$ \\
 & Ours & $26.0\%$ & $23.0\%$ & $27.3\%$ & $20.3\%$ & $6.0\%$ \\
 & Ours-C & $25.0\%$ & $21.7\%$ & $28.7\%$ & $19.0\%$ & $5.3\%$ \\
 & Ours, prototype selection & $32.3\%$ & $32.3\%$ & $36.7\%$ & $22.0\%$ & $6.7\%$ \\ \midrule
\addlinespace[2pt]
\multirow{4}{*}{$10^{-5}$} & NAFG & $0.0\%$ & $0.0\%$ & $0.3\%$ & $0.7\%$ & $0.0\%$ \\
 & Ours & $23.7\%$ & $19.0\%$ & $21.3\%$ & $14.7\%$ & $2.0\%$ \\
 & Ours-C & $22.3\%$ & $17.7\%$ & $25.7\%$ & $14.3\%$ & $3.0\%$ \\
 & Ours, prototype selection & $23.3\%$ & $25.3\%$ & $27.0\%$ & $17.0\%$ & $4.0\%$ \\ \midrule
\addlinespace[2pt]
\multirow{4}{*}{$10^{-6}$} & NAFG & $0.0\%$ & $0.0\%$ & $0.0\%$ & $0.3\%$ & $0.0\%$ \\
 & Ours & $14.3\%$ & $12.0\%$ & $10.3\%$ & $2.3\%$ & $1.0\%$ \\
 & Ours-C & $14.0\%$ & $13.3\%$ & $14.0\%$ & $4.3\%$ & $1.0\%$ \\
 & Ours, prototype selection & $10.0\%$ & $15.7\%$ & $11.7\%$ & $7.0\%$ & $1.0\%$ \\
\bottomrule
\end{tabular}
\end{table}

\paragraph{Ordering Agreement.}
Measured as in Appendix~\ref{app:conjtransfer}, the prototype's ordering agreement with each of the five other models is $0.134$ to $0.218$, against $0.497$ to $0.753$ for every pair among those five.
The agreement remains positive at all $300$ evaluated references, with a minimum of $0.044$.
The prototype therefore lies at the low end of both ordering agreement and attack success, although one target model cannot establish a causal relation between the two.

\FloatBarrier

%% file: sections/additional_tables.tex
\begin{table}[H]
\centering\small
\caption{ASRs across the complete operating-point grid on all $115{,}390$ eligible reference--class pairs.
Shading marks models used by Ours-C; ArcFace is omitted because every construction uses it.
Each $\alpha$ is a false match rate, applied as the threshold $\tau_\alpha$ calibrated on that target model.}
\label{tab:far}
\setlength{\tabcolsep}{7pt}
\renewcommand{\arraystretch}{0.92}
\definecolor{selused}{gray}{0.90}
\begin{tabular}{l rrrr}
\toprule
Method & AdaFace & TopoFR-R100 & TransFace-L & ViT-KPRPE \\
\midrule
\multicolumn{5}{l}{\emph{$\alpha=10^{-3}$}} \\[1pt]
\quad NAFG & $98.7\%$ & $96.2\%$ & $82.8\%$ & $87.2\%$ \\
\quad Ours & $97.7\%$ & $96.7\%$ & $89.7\%$ & $95.9\%$ \\
\quad Ours-C & \cellcolor{selused}$98.7\%$ & \cellcolor{selused}$98.6\%$ & $96.1\%$ & $97.7\%$ \\ \midrule
\addlinespace[1pt]
\multicolumn{5}{l}{\emph{$\alpha=10^{-4}$}} \\[1pt]
\quad NAFG & $92.8\%$ & $82.8\%$ & $58.5\%$ & $62.5\%$ \\
\quad Ours & $96.6\%$ & $92.4\%$ & $77.3\%$ & $89.6\%$ \\
\quad Ours-C & \cellcolor{selused}$98.6\%$ & \cellcolor{selused}$98.2\%$ & $89.3\%$ & $93.7\%$ \\ \midrule
\addlinespace[1pt]
\multicolumn{5}{l}{\emph{$\alpha=10^{-5}$}} \\[1pt]
\quad NAFG & $69.5\%$ & $51.8\%$ & $29.4\%$ & $29.1\%$ \\
\quad Ours & $91.4\%$ & $79.8\%$ & $58.2\%$ & $74.0\%$ \\
\quad Ours-C & \cellcolor{selused}$97.5\%$ & \cellcolor{selused}$95.2\%$ & $74.6\%$ & $81.1\%$ \\ \midrule
\addlinespace[1pt]
\multicolumn{5}{l}{\emph{$\alpha=10^{-6}$}} \\[1pt]
\quad NAFG & $0.2\%$ & $0.4\%$ & $0.3\%$ & $0.1\%$ \\
\quad Ours & $8.0\%$ & $9.2\%$ & $5.0\%$ & $2.8\%$ \\
\quad Ours-C & \cellcolor{selused}$14.0\%$ & \cellcolor{selused}$21.0\%$ & $8.7\%$ & $3.1\%$ \\
\bottomrule
\end{tabular}
\end{table}

%% file: sections_revision/appendix_perturbation.tex
\subsection{Comparison with Adversarial Face Attack Baselines}
\label{app:perturbation}
\revtext{MasterFace attacks seek broad acceptance across enrolled identities~\citep{nguyen2022master,paik2026casting}.
Targeted impersonation seeks acceptance as a designated identity, without necessarily requiring a chosen attribute change.
Our objective requires both acceptance against a specified reference image and assignment to a chosen attribute class different from the reference's.
An impersonation attack can therefore serve as a functional baseline when it starts from a chosen-class image and preserves that attribute while achieving reference acceptance.
We compare pixel-space and diffusion-based attacks under this joint criterion, accounting for their required source image.}

\paragraph{Setting.}
Both attacks start from an image of a person assigned to the chosen class and modify it until the target model accepts it as the reference identity.
For each reference, we draw this source uniformly from normalized ranks $0.50$ to $0.80$ under $E_S$ and keep it fixed across methods, avoiding an image already close to the reference.
Sibling-Attack~\citep{li2023sibling} is the pixel-space one, run from the authors' released implementation at their schedule of $200$ outer and $5$ inner steps.
Its attribute branch retains the released recognizer, while its face-recognition branch uses the same surrogate pool as our method; we report $\epsilon\in\{8/255,16/255\}$ in $L_\infty$.
The diffusion baseline of~\citet{salar2025enhancing} inverts and optimizes the source image in its generator space using the released configuration.
We report ASR as defined in Section~\ref{sec:evaluation} on the same $1{,}500$ references for every method.
The evaluation models and operating points follow Table~\ref{tab:main}.
A service that finds no face in an image counts that image as a failure rather than dropping it.

\paragraph{Single and Ensemble Baselines.}
Commercial queries were run only for the three-surrogate versions of the baselines.
Table~\ref{tab:app-perturbation-surrogates} verifies this choice on the open-source targets: the ensemble increases ASR for both baselines at every operating point.
The remaining comparisons therefore use the ensemble version of each baseline.

\begin{table}[H]
\centering\small
\setlength{\tabcolsep}{5.4pt}
\caption{ASR of the image-modifying baselines with one or three surrogates.
    Results are macro-averaged over the five chosen classes.}
\label{tab:app-perturbation-surrogates}
\begin{tabular}{l ccc ccc}
\toprule
& \multicolumn{3}{c}{TransFace-L} & \multicolumn{3}{c}{ViT-KPRPE} \\
\cmidrule(lr){2-4}\cmidrule(lr){5-7}
Method & $10^{-4}$ & $10^{-5}$ & $10^{-6}$ & $10^{-4}$ & $10^{-5}$ & $10^{-6}$ \\
\midrule
\multicolumn{7}{l}{\textit{Single surrogate}} \\
Sibling, $\epsilon{=}8/255$ & 6.6\% & 2.1\% & 0.1\% & 9.9\% & 3.3\% & 0.1\% \\
Sibling, $\epsilon{=}16/255$ & 20.4\% & 10.1\% & 0.7\% & 25.4\% & 12.4\% & 0.2\% \\
Diffusion & 32.7\% & 16.4\% & 0.9\% & 53.7\% & 26.9\% & 0.7\% \\ \midrule
\addlinespace[3pt]
\multicolumn{7}{l}{\textit{Ensemble of three}} \\
Sibling, $\epsilon{=}8/255$ & 29.3\% & 14.7\% & 1.1\% & 38.6\% & 19.5\% & 0.7\% \\
Sibling, $\epsilon{=}16/255$ & 50.7\% & 35.2\% & 5.5\% & 59.0\% & 39.7\% & 3.5\% \\
Diffusion & \textbf{77.4\%} & \textbf{57.8\%} & \textbf{9.3\%} & \textbf{84.6\%} & \textbf{65.4\%} & \textbf{5.5\%} \\
\bottomrule
\end{tabular}
\end{table}

\paragraph{Comparison under the Common Success Criterion.}
Table~\ref{tab:app-perturbation-full} compares the methods on their shared functionality: producing the chosen attribute while inducing reference-identity acceptance.
The adversarial baselines modify a supplied source image, whereas the representation-space constructions do not require one.
\revtext{Ours and Ours-C exceed all image-modifying baselines in every column.}
Ours-C exceeds Ours in nine columns; Ours is higher by $0.2$ points under ViT-KPRPE at FMR$=10^{-6}$.

\begin{table}[H]
\centering\small
\setlength{\tabcolsep}{2.8pt}
\caption{ASR on the common $1{,}500$-reference sample, macro-averaged over the five chosen classes.
    Sibling and Diffusion require a source image; NAFG, Ours, and Ours-C do not.}
\label{tab:app-perturbation-full}
\begin{tabular}{l ccc ccc @{\hspace{6pt}} cc cc}
\toprule
& \multicolumn{6}{c}{Open source} & \multicolumn{4}{c}{Commercial} \\
\cmidrule(lr){2-7}\cmidrule(lr){8-11}
& \multicolumn{3}{c}{TransFace-L} & \multicolumn{3}{c}{ViT-KPRPE} & \multicolumn{2}{c}{AWS} & \multicolumn{2}{c}{Tencent} \\
\cmidrule(lr){2-4}\cmidrule(lr){5-7}\cmidrule(lr){8-9}\cmidrule(lr){10-11}
Method & $10^{-4}$ & $10^{-5}$ & $10^{-6}$ & $10^{-4}$ & $10^{-5}$ & $10^{-6}$ & $80$ & $99$ & $50$ & $60$ \\
\midrule
Sibling, $\epsilon{=}8/255$ & 29.3\% & 14.7\% & 1.1\% & 38.6\% & 19.5\% & 0.7\% & 11.9\% & 2.1\% & 16.5\% & 9.6\% \\
Sibling, $\epsilon{=}16/255$ & 50.7\% & 35.2\% & 5.5\% & 59.0\% & 39.7\% & 3.5\% & 25.5\% & 7.5\% & 34.7\% & 25.3\% \\
NAFG & 56.0\% & 32.6\% & 2.7\% & 62.3\% & 33.7\% & 1.1\% & 37.3\% & 7.5\% & 26.0\% & 14.7\% \\
Diffusion & 77.4\% & 57.8\% & 9.3\% & 84.6\% & 65.4\% & 5.5\% & 31.0\% & 7.3\% & 27.8\% & 17.3\% \\
\midrule
Ours & 86.0\% & 72.9\% & 27.7\% & 95.4\% & 85.9\% & \textbf{25.5\%} & 71.5\% & 33.5\% & 71.1\% & 55.2\% \\
Ours-C & \textbf{95.8\%} & \textbf{87.5\%} & \textbf{31.9\%} & \textbf{98.0\%} & \textbf{92.5\%} & 25.3\% & \textbf{88.1\%} & \textbf{41.7\%} & \textbf{84.4\%} & \textbf{66.3\%} \\
\bottomrule
\end{tabular}
\end{table}

\paragraph{Qualitative Comparison.}
ASR places all methods under a common success criterion but does not show the different inputs and outputs behind it.
Sibling and Diffusion transform a supplied source image from the chosen class, whereas Ours-C forms its output without such an image.
Table~\ref{tab:app-perturbation-qual} shows two cases in which every method satisfies the chosen-attribute condition, clears both open-source targets at FMR $10^{-4}$, and clears the default thresholds of both commercial services.
In both cases, the reference is assigned to the opposite class and the supplied source to the chosen class.

\begin{table}[H]
\centering
\caption{Outputs on two common successful cases.
    Source is required only by Sibling and Diffusion; the final row of each block reports AWS and Tencent similarity scores.}
\label{tab:app-perturbation-qual}
\setlength{\tabcolsep}{2pt}
\renewcommand{\arraystretch}{1.1}
\resizebox{0.82\textwidth}{!}{%
\begin{tabular}{@{}l cccccc@{}}
\toprule
 & Reference & Source & Ours-C & Diffusion & \tcell{Sibling}{$\epsilon=\frac{8}{255}$} & \tcell{Sibling}{$\epsilon=\frac{16}{255}$} \\
\midrule
\multicolumn{7}{l}{\textit{Chosen class: Female}} \\[2pt]
\qlab{} & \includegraphics[width=\qcell]{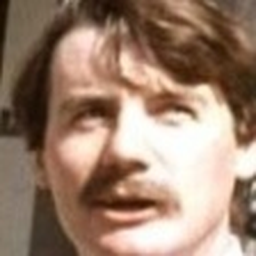} & \includegraphics[width=\qcell]{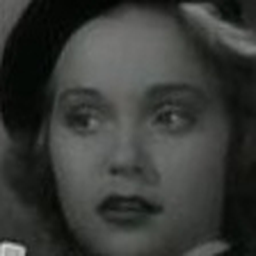} & \includegraphics[width=\qcell]{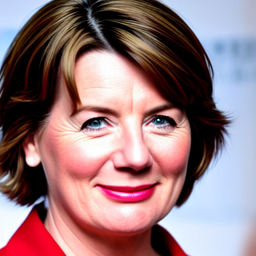} & \includegraphics[width=\qcell]{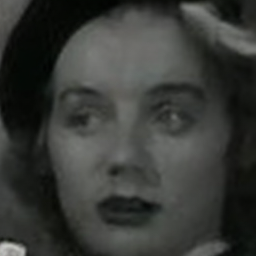} & \includegraphics[width=\qcell]{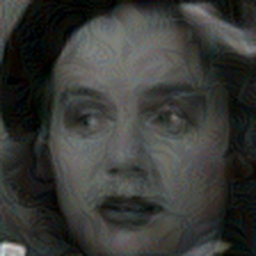} & \includegraphics[width=\qcell]{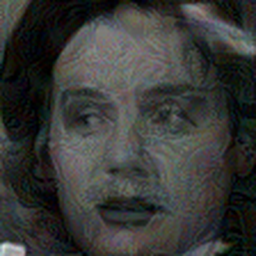} \\[2pt]
AWS / Tencent & --- & $2.3\,/\,19.1$ & $93.0\,/\,81.3$ & $92.7\,/\,72.9$ & $99.3\,/\,71.1$ & $99.9\,/\,100.0$ \\
\midrule
\multicolumn{7}{l}{\textit{Chosen class: Black}} \\[2pt]
\qlab{} & \includegraphics[width=\qcell]{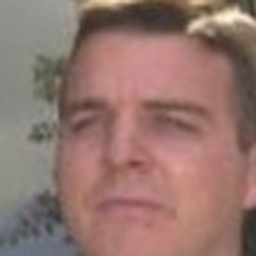} & \includegraphics[width=\qcell]{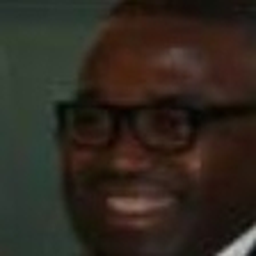} & \includegraphics[width=\qcell]{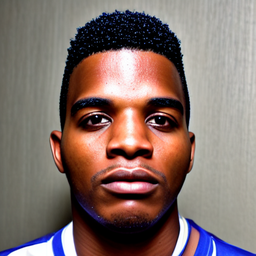} & \includegraphics[width=\qcell]{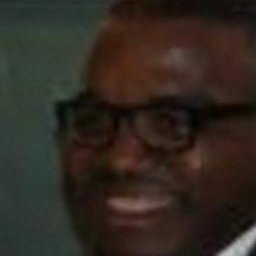} & \includegraphics[width=\qcell]{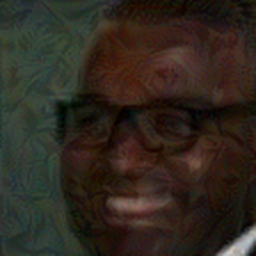} & \includegraphics[width=\qcell]{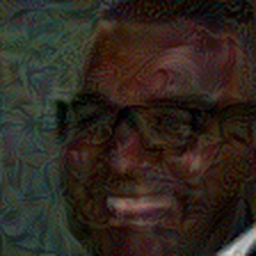} \\[2pt]
AWS / Tencent & --- & $0.5\,/\,9.3$ & $97.6\,/\,75.4$ & $84.3\,/\,53.4$ & $93.6\,/\,58.6$ & $95.5\,/\,92.9$ \\
\bottomrule
\end{tabular}}
\end{table}

%% file: sections/appendix_gallery.tex
\subsection{Effect of Gallery Database and Size}
\label{app:gallery}
The main evaluation draws each class gallery from WebFace42M.
We vary the source database and the number of available gallery images separately to test whether the observed advantage depends on either choice.

\paragraph{Gallery Database.}
We replace the WebFace42M gallery with VGGFace2~\citep{cao2018vggface2}, align its class representations to the fixed inverse model, and retain all other evaluation settings.
The attribute subsphere is also refitted on the replacement gallery.

\begin{table}[H]
\centering\small
\setlength{\tabcolsep}{5.4pt}
\caption{ASR with a VGGFace2 gallery on the same $1{,}500$ references, macro-averaged within gender and race.}
\label{tab:app-gallery}
\begin{tabular}{ll ccc ccc}
\toprule
& & \multicolumn{3}{c}{TransFace-L} & \multicolumn{3}{c}{ViT-KPRPE} \\
\cmidrule(lr){3-5}\cmidrule(lr){6-8}
Group & Method & $10^{-4}$ & $10^{-5}$ & $10^{-6}$ & $10^{-4}$ & $10^{-5}$ & $10^{-6}$ \\
\midrule
Gender & NAFG & 58.8\% & 35.5\% & 3.8\% & 69.5\% & 38.8\% & 0.8\% \\
 & Ours & 82.0\% & 64.8\% & 19.8\% & 92.2\% & 81.2\% & \textbf{17.7\%} \\
 & Ours-C & \textbf{92.0\%} & \textbf{79.3\%} & \textbf{20.3\%} & \textbf{96.2\%} & \textbf{84.5\%} & 17.5\% \\ \midrule
\addlinespace[2pt]
Race & NAFG & 56.8\% & 30.8\% & 2.2\% & 58.4\% & 31.9\% & 1.1\% \\
 & Ours & 69.9\% & 47.4\% & 12.9\% & 82.8\% & 63.2\% & \textbf{12.9\%} \\
 & Ours-C & \textbf{79.4\%} & \textbf{58.8\%} & \textbf{13.7\%} & \textbf{84.4\%} & \textbf{64.3\%} & 12.1\% \\
\bottomrule
\end{tabular}
\end{table}

Both Ours and Ours-C exceed NAFG in every reported cell, and Ours-C is generally strongest except at the strictest ViT-KPRPE operating point.
Thus, the advantage over NAFG persists with a gallery drawn from a different database.
Because only the replacement gallery is aligned and a fixed $\ell$ represents different gallery fractions, this experiment compares method ordering rather than absolute rates with Table~\ref{tab:main}.

\paragraph{Gallery Size.}
We next sweep the size of the gated WebFace42M gallery for Ours-C while fixing the same $1{,}500$ references, $\ell=2^{10}$, Arc2Face, and every other evaluation setting.
For each class, one seeded permutation defines nested subsets, so only the number of available images changes across the sweep.
The largest common size is $2^{19}$, set by the smallest class gallery.

\begin{table}[H]
\centering\small
\setlength{\tabcolsep}{5.4pt}
\caption{ASR of Ours-C as the size of the gated WebFace42M class gallery is swept, on the same $1{,}500$ references, macro-averaged within gender and within race.
The draws are nested, $\ell=2^{10}$ throughout, and $2^{19}$ is the largest size every class can supply.}
\label{tab:app-gallery-size}
\begin{tabular}{ll cc cc}
\toprule
& & \multicolumn{2}{c}{TransFace-L} & \multicolumn{2}{c}{ViT-KPRPE} \\
\cmidrule(lr){3-4}\cmidrule(lr){5-6}
Group & Gallery rows & $10^{-4}$ & $10^{-5}$ & $10^{-4}$ & $10^{-5}$ \\
\midrule
Gender & $4{,}096$ & 85.0\% & 62.7\% & 90.8\% & 69.2\% \\
 & $16{,}384$ & 91.7\% & 78.0\% & 96.0\% & 84.5\% \\
 & $65{,}536$ & 95.7\% & 85.5\% & 97.8\% & 92.5\% \\
 & $262{,}144$ & 96.0\% & 89.8\% & 97.8\% & 94.8\% \\
 & $524{,}288$ & \textbf{97.3\%} & \textbf{92.5\%} & \textbf{98.5\%} & \textbf{96.8\%} \\ \midrule
\addlinespace[2pt]
Race & $4{,}096$ & 52.1\% & 29.6\% & 60.2\% & 34.2\% \\
 & $16{,}384$ & 81.6\% & 56.6\% & 85.9\% & 62.4\% \\
 & $65{,}536$ & 88.8\% & 70.8\% & 93.7\% & 76.7\% \\
 & $262{,}144$ & 91.1\% & 76.2\% & \textbf{95.2\%} & 81.8\% \\
 & $524{,}288$ & \textbf{92.2\%} & \textbf{77.4\%} & 94.9\% & \textbf{85.1\%} \\
\bottomrule
\end{tabular}
\end{table}

ASR rises most rapidly through $2^{16}$ gallery images.
Increasing the gallery from $2^{16}$ to $2^{19}$ adds at most $3.4$ points at $\alpha=10^{-4}$, while gains of $4.3$--$8.4$ points remain at $\alpha=10^{-5}$.
The construction therefore obtains most of its loose-threshold performance without the full gallery, whereas stricter verification continues to benefit from additional images.